\documentclass[11pt]{article}

\usepackage[margin=1in]{geometry}
\usepackage{amsmath,amssymb,amsthm,mathtools}
\usepackage{booktabs}
\usepackage{array}
\usepackage{enumerate}
\usepackage{microtype}
\usepackage{authblk}
\usepackage{aliascnt}
\usepackage{algorithm}
\usepackage[noend]{algpseudocode}
\usepackage[numbers,sort&compress]{natbib}
\usepackage[hidelinks]{hyperref}
\usepackage[nameinlink,capitalize,noabbrev]{cleveref}
\usepackage{xcolor}

\makeatletter
\def\theHALG@line{\thealgorithm.\arabic{ALG@line}}
\makeatother

\newtheorem{theorem}{Theorem}[section]

\newaliascnt{lemma}{theorem}
\newtheorem{lemma}[lemma]{Lemma}
\aliascntresetthe{lemma}

\newaliascnt{proposition}{theorem}
\newtheorem{proposition}[proposition]{Proposition}
\aliascntresetthe{proposition}

\newaliascnt{corollary}{theorem}
\newtheorem{corollary}[corollary]{Corollary}
\aliascntresetthe{corollary}

\theoremstyle{definition}
\newaliascnt{definition}{theorem}

\aliascntresetthe{definition}

\newaliascnt{remark}{theorem}
\newtheorem{remark}[remark]{Remark}
\aliascntresetthe{remark}

\crefname{theorem}{Theorem}{Theorems}
\crefname{lemma}{Lemma}{Lemmas}
\crefname{proposition}{Proposition}{Propositions}
\crefname{corollary}{Corollary}{Corollaries}
\crefname{definition}{Definition}{Definitions}
\crefname{remark}{Remark}{Remarks}
\crefname{algorithm}{Algorithm}{Algorithms}
\crefname{appendix}{Appendix}{Appendices}

\newcommand{\PAV}{\mathrm{PAV}}
\newcommand{\HE}{\mathrm{HE}}

\title{\bf On the Complexity of the Droop Core+ and \\ Local Search Proportional Approval Voting}
\author[1]{Tzeh Yuan Neoh}
\author[2]{Nicholas Teh}
\affil[1]{Harvard University, USA}
\affil[2]{University of Oxford, UK}
\date{\empty}

\begin{document}
\maketitle

\begin{abstract}
The core+ is among the most demanding proportionality notions for approval-based committee elections.
Becker, Greger, and Peters (2026) showed that a committee in the core+ always exists, even at the Droop quota, which protects smaller groups than the Hare quota and is widely used in practice.
While such a committee can be computed efficiently at the Hare quota, we show that finding one at the Droop quota is PLS-complete, and the same holds for two related conditions based on proportional approval voting (PAV).
Local search PAV may need a number of swaps exponential in the committee size, and predicting its outcome is PSPACE-complete.
On the positive side, a committee in the Droop core+ can be computed in time exponential only in the smaller of the committee size and the maximum ballot length.
In contrast, deciding whether a candidate belongs to such a committee is NP-complete even for ballots of size two.
\end{abstract}

\section{Introduction}\label{sec:intro}

Electing a committee is a fundamental task in collective decision making, with applications ranging from choosing the members of a parliament or a board to selecting projects to fund or items to show to users~\citep{LacknerSk23}.
In the approval-based model, each voter approves a subset of the candidates, and the goal is to select a committee of $k$ candidates.
A central concern is \emph{proportional representation}: a group of voters that makes up a large part of the electorate and agrees on sufficiently many candidates should be able to influence a correspondingly large part of the committee.
For example, if the committee has ten seats and a third of the voters approve the same five candidates, then these voters deserve roughly three of the seats.

Among the proportionality notions studied in the literature, arguably the most demanding is the \emph{core}~\citep{AzizBrCo17}.
Writing $n$ for the number of voters, the core entitles every group of voters to one seat per $n/k$ voters (the \emph{Hare quota}) and requires that no group can use its entitlement to propose a set of candidates that gives each of its members more approved candidates than the committee does.
Whether a committee in the core always exists was a well-known open question (see, e.g., \citep{Peters25}), until \citet{BeckerGrPe26} recently answered it in the affirmative.
In fact, they proved the existence of committees satisfying a stronger notion called \emph{core+}, which also rules out deviations in which voters participate only fractionally.
Their proof is based on local search: a committee that cannot be improved by replacing one of its members, with respect to a carefully designed \emph{harmonic entropy} objective, lies in the core+.
Moreover, at the Hare quota, each swap performed by their algorithm increases the objective by a noticeable amount, so a committee in the core+ can be computed in polynomial time.

The situation is different at the \emph{Droop quota} $n/(k+1)$~\citep{Droop1881}, which entitles smaller groups to representation and therefore leads to a more demanding requirement.
The Droop quota is used in most practical implementations of the single transferable vote, including national elections in Australia, Ireland, and Malta~\citep{CaseyEl26}.
It is also the smallest quota that one can hope to guarantee: if the voters form $k+1$ groups of equal size, each approving a different candidate, then one of these groups receives no seat even though it contains $n/(k+1)$ voters.
For this reason, the Droop versions of proportionality notions protect a group only if it is strictly larger than the quota times the number of seats that it demands.
\citet{BeckerGrPe26} established the existence of a committee in the Droop core+ by a limit argument, gave a polynomial-time algorithm for the ordinary Droop core, and showed that a committee in the Droop core+ up to a factor $1+\varepsilon$ can be computed in time polynomial in the input size and $1/\varepsilon$.
However, the improvement guaranteed in each step of their local search vanishes at the Droop quota, and they left open whether a committee in the Droop core+ can be computed exactly in polynomial time.

A closely related requirement comes from \emph{proportional approval voting (PAV)}, the rule of \citet{Thiele1895} that selects a committee maximizing the sum of the voters' utilities, where a voter who approves $t$ members of the committee has utility $1+\frac12+\dots+\frac1t$.
Adding a candidate $c$ to a committee increases its PAV score by $\frac{1}{t+1}$ for each voter who approves $c$ and $t$ members of the committee.
This increase is the size of a fractional deviation in which the voters who approve $c$ propose $c$ alone, each participating to an extent that decreases with her number of approved members.
Consequently, the Droop core+ implies \emph{bounded PAV improvement (BPI)}, which requires that adding a single candidate to the committee does not increase its PAV score by more than $n/(k+1)$;\footnote{The name is due to \citet{GolzYa26}, who used the Hare quota and required the increase to be strictly less than $n/k$; at that quota, the condition underlies the proof of \citet{BrillGoPe24} that PAV committees are in the core of party-approval elections, and, as observed by \citet{Casey26}, a committee satisfying it can be found in polynomial time by the local search algorithm of \citet{AzizElHu18} described below. Throughout this paper, BPI refers to the Droop version.} in fact, BPI is equivalent to ruling out the deviations of the Droop core+ that propose a single candidate.

\citet{Casey26} asked whether a committee satisfying BPI can be computed in polynomial time.
Every PAV committee satisfies BPI, but computing a PAV committee is NP-hard~\citep{AzizGaGu15,SkowronFaLa16}.
A natural alternative is \emph{local search PAV}, which starts from an arbitrary committee and repeatedly replaces a member by a nonmember as long as this increases the PAV score; every committee at which it stops satisfies BPI.
\citet{AzizElHu18} showed that if one only performs swaps that increase the PAV score by at least $n/k^2$, local search PAV terminates in polynomial time and still provides strong proportionality guarantees, but this variant is not known to guarantee BPI~\citep{Casey26}.
Without such a threshold, \citet{KraiczyEl24} showed that local search PAV can take $\Omega(k^{\log k})$ swaps when the improving swap in each step is chosen lexicographically.

These results leave a gap between existence and efficient computation at the Droop quota.
Can a committee in the Droop core+, or at least one satisfying BPI, be computed in polynomial time?
And how many swaps may local search PAV need before it reaches a committee satisfying BPI?

In this paper, we answer the first question in the negative under a standard complexity assumption, and give an unconditional exponential lower bound for the second.
We also show that it is intractable to select a committee in the Droop core+ that contains a given candidate, and to predict the committee returned by local search PAV.
On the other hand, we show that a committee in the Droop core+ can be computed efficiently when ballots are short or the committee is small.
Intuitively, the difficulty of finding such a committee comes from violations of BPI by exponentially small amounts, which can only occur when both the ballots and the committee are large.
In contrast, selecting a committee in the Droop core+ that contains a given candidate and predicting local search PAV remain hard even when every voter approves at most two candidates.

\subsection{Our Results}\label{subsec:results}

We describe the model formally in \cref{sec:prelim}.
All of our hardness results hold for elections with unweighted, explicitly listed ballots, so they do not rely on large voter weights.

Our hardness results rest on a simple identity, which we establish in \cref{sec:slots}.
Suppose that the candidates are partitioned into $k+1$ \emph{slots} and every voter approves at least one candidate in every set that contains one candidate from each slot.
For a committee $W$ with one empty slot and a candidate $c$ in that slot, the amount by which the gain from adding $c$ to $W$ exceeds the Droop quota equals the average PAV score of the $k+1$ committees obtained by removing one candidate from $W\cup\{c\}$, minus the PAV score of $W$ (\cref{lem:mean}).
Indeed, over the $k+1$ ways of removing one candidate from $W\cup\{c\}$, each voter loses exactly one unit of PAV score in total, so a removal costs exactly the Droop quota on average.
Thus, comparing the gain from adding a candidate with the Droop quota amounts to comparing PAV scores of committees.
We then show that the PAV scores of committees with one empty slot can be prescribed, up to an additive constant and a positive factor, by polynomially many voters, even when the prescribed values are exponentially large integers (\cref{lem:realize}); the proof of this lemma is given in \cref{sec:realize}.
In \cref{sec:encode}, we use these tools to encode into committee elections local search for every objective that is a sum of terms, each depending on at most three binary variables, where each variable appears in at most five terms; an example is the cut weight in local max-cut on graphs of maximum degree five (\cref{prop:encode}).
In the resulting elections, the committees in the Droop core+, the committees satisfying BPI, and the locally optimal committees coincide, and they correspond to the local optima of the encoded problem.
This construction may be of independent interest beyond elections: the PAV score is a sum of concave functions of the numbers of approved members, and hence a monotone submodular function.
For monotone submodular functions in general, the results of \citet{SchafferYa91} on graph partitioning with swaps (see also \citep[Section~5.3]{Tscheuschner12}) already imply that finding an exact local optimum with respect to single swaps under a cardinality constraint is PLS-complete, that local search may take exponentially many steps, and that its outcome is PSPACE-complete to predict.
Indeed, the weight of the cut between a set and its complement, plus a large multiple of the size of the set, is such a function.
Our results show that the same holds even for the PAV score with unweighted voters, each of whom contributes the same harmonic function of her utility.

In \cref{sec:find}, we show that finding a committee in the Droop core+ is PLS-complete, and the same holds for finding a committee that satisfies BPI and for finding a committee that is locally optimal for PAV with respect to single swaps (\cref{thm:pls}).
Hence, none of these tasks can be performed in polynomial time unless every problem in the class PLS of polynomial local search problems~\citep{JohnsonPaYa88} can, including local max-cut and computing a pure Nash equilibrium of a congestion game, for which no polynomial-time algorithms are known~\citep{SchafferYa91,FabrikantPaTa04}.
As a consequence, the running time of the approximation algorithm of Becker et al.\ cannot be improved to a polynomial in the input size and $\log(1/\varepsilon)$ under the same assumption (\cref{cor:approx}).
Next, we show that local search PAV may need $2^{\Omega(k)}$ swaps to reach even a committee that satisfies BPI, regardless of which improving swap is chosen in each step (\cref{thm:long}), and even when it starts from the committee returned by approval voting, sequential PAV, or reverse sequential PAV, with any tie-breaking (\cref{thm:starts}).
The same holds for local search with respect to harmonic entropy at any quota between the Droop and the Hare quota.
At the Hare quota, this does not contradict the polynomial running time of the algorithm of Becker et al., because their algorithm only performs swaps that increase the objective by a noticeable amount and stops once it reaches the Hare core+, whereas we allow every improving swap and ask for BPI at the Droop quota.
Compared with the bound of Kraiczy and Elkind, our bound is exponential and applies to every way of choosing improving swaps, including steepest ascent.

When several committees are in the Droop core+, one may wish to choose among them according to further criteria, for example, by including an incumbent or a popular project.
In \cref{sec:select}, we show that deciding whether a given candidate belongs to some committee in the Droop core+ is NP-complete, deciding whether it belongs to every such committee is coNP-complete, and counting these committees is \#P-complete (\cref{thm:select}).
We then show that deciding whether local search PAV elects a given candidate is PSPACE-complete, regardless of how the improving swaps are chosen and even when local search starts from the outcome of one of the three rules above (\cref{thm:predict}).
Thus, unless NP $=$ PSPACE, knowing which committees are in the Droop core+ is easier than knowing which one local search will find.
In \cref{sec:party}, we show that most of our hardness results extend to party-approval elections, in which the candidates form parties of identical candidates, even though the Droop core+ coincides with BPI in such elections (\cref{thm:party}).

On the positive side, in \cref{sec:short}, we consider local search with respect to the harmonic entropy objective of Becker et al.\ at the exact Droop quota.
Our main structural result shows that once this local search can no longer make noticeable progress, the Droop core+ coincides with BPI; that is, a violation of the Droop core+ can only come from a single candidate (\cref{thm:collapse}).
This stands in contrast to arbitrary committees, for which BPI is strictly weaker than even the ordinary Droop core.
In particular, every committee that cannot be improved by a single swap with respect to harmonic entropy at the Droop quota is in the Droop core+, which gives a direct proof of the existence result of Becker et al.\ (\cref{cor:localopt}).
Short ballots arise naturally when each voter is familiar with only a few candidates, whereas our hardness results use ballots whose length grows with the input size.
If every voter approves at most $d$ candidates, then the increase in the PAV score from adding a candidate is a multiple of $1/\operatorname{lcm}(1,\dots,d)$, so a violation of BPI cannot be arbitrarily small; by \cref{thm:collapse}, local search therefore makes noticeable progress in each step until it reaches a committee in the Droop core+.
As a consequence, a committee in the Droop core+ can be computed in time $2^{O(\min\{d,k\})}\cdot\mathrm{poly}(n,m)$, which is polynomial when $\min\{d,k\} = O(\log(n+m))$ (\cref{thm:short}); the same bound holds for BPI.
By \cref{thm:long}, local search cannot avoid the exponential dependence on $\min\{d,k\}$, so these bounds are tight for local search up to the constant in the exponent.
When $\min\{d,k\} = O(\log(n+m))$, local search PAV also takes only polynomially many swaps, so predicting its outcome becomes easier: the prediction problems above are then in NP or coNP, and with a deterministic rule for choosing the swaps, the outcome can be computed in polynomial time.

In \cref{sec:short-hard}, we show that these positive results do not extend to selection and prediction.
Even when every voter approves at most two candidates, all of the selection problems above remain NP-complete, coNP-complete, and \#P-complete, respectively (\cref{thm:select2,thm:predict2}).
In the elections that we construct for selection, every run of local search PAV ends at the same committee in the Droop core+, and the difficulty comes from the remaining such committees, which correspond to the satisfying assignments of a Boolean formula.
Moreover, deciding whether a given candidate belongs to some committee in the Droop core+ is W[1]-hard with respect to the committee size, whereas finding some committee in the Droop core+ is fixed-parameter tractable (\cref{thm:select2}), and the problem remains NP-hard for the ordinary Droop core, even though a committee in the ordinary Droop core can be computed in polynomial time~\citep{BeckerGrPe26} (\cref{prop:ordinary}).
Finally, predicting the outcome of local search PAV is NP-complete for ballots of size two (\cref{thm:predict2}): although every run is short, the choice among improving swaps, even among those with the largest gain, can encode an arbitrary truth assignment.

A summary of our results can be found in \cref{tab:summary}.

\begin{table}[t]
\centering
\small
\newcommand{\cell}[2]{\begin{tabular}[c]{@{}c@{}}#1\\ (#2)\end{tabular}}
\begin{tabular}{@{}>{\raggedright\arraybackslash}p{4.3cm}ccc@{}}
\toprule
 & General ballots & Party-approval & Ballots of length at most $d$ \\
\midrule
Finding a committee in the Droop core+ & \cell{PLS-complete}{Thm.~\ref{thm:pls}} & \cell{PLS-complete}{Thm.~\ref{thm:party}} & \cell{$2^{O(\min\{d,k\})}\cdot\mathrm{poly}(n,m)$}{Thm.~\ref{thm:short}} \\
\addlinespace
Finding a committee satisfying BPI & \cell{PLS-complete}{Thm.~\ref{thm:pls}} & \cell{PLS-complete}{Thm.~\ref{thm:party}} & \cell{$2^{O(\min\{d,k\})}\cdot\mathrm{poly}(n,m)$}{Sec.~\ref{sec:short}} \\
\addlinespace
Number of swaps of local search PAV & \cell{$2^{\Omega(k)}$}{Thms.~\ref{thm:long} and~\ref{thm:starts}} & \cell{$2^{\Omega(k)}$}{Thm.~\ref{thm:party}} & \cell{$n\cdot 2^{O(\min\{d,k\})}$}{Sec.~\ref{sec:short}} \\
\addlinespace
Is $c$ in some committee in the Droop core+? & \cell{NP-complete}{Thm.~\ref{thm:select}} & \cell{NP-complete}{Rem.~\ref{rem:party}} & \cell{NP-complete for $d = 2$}{Thm.~\ref{thm:select2}} \\
\addlinespace
Does local search PAV elect $c$? & \cell{PSPACE-complete}{Thm.~\ref{thm:predict}} & \cell{PSPACE-complete}{Rem.~\ref{rem:party}} & \cell{NP-complete$^*$ for $d = 2$}{Thm.~\ref{thm:predict2}} \\
\bottomrule
\end{tabular}
\caption{Summary of our results. The third row refers to the largest number of swaps that local search PAV may need to reach a committee satisfying BPI, whichever improving swap is chosen in each step; since $\min\{d,k\}\le k$, the lower bound of $2^{\Omega(k)}$ is also a lower bound of $2^{\Omega(\min\{d,k\})}$. The results on finding a locally optimal committee are the same as for BPI. In party-approval elections, the last two rows ask whether the party of $c$ receives a seat. $^*$If $\min\{d,k\} = O(\log(n+m))$, deciding whether some run of local search PAV elects $c$ is in NP and deciding whether every run does is in coNP; both problems are hard for a given starting committee already when $d = 2$, whereas the outcome of local search with a deterministic rule for choosing the swaps can be computed in polynomial time.}
\label{tab:summary}
\end{table}

\subsection{Related Work}\label{subsec:related}

\paragraph{Proportionality notions.}
Proportional representation in approval-based committee elections has received substantial attention over the past decade; we refer to the book by \citet{LacknerSk23} for an overview.
Following the introduction of justified representation and its extensions by \citet{AzizBrCo17} and \citet{SanchezFernandezElLa17}, a long line of work has studied the core.
Before its existence was established, \citet{JiangMuWa20} showed that a constant-factor approximation of the core always exists, and \citet{Peters25} proved that the core is nonempty when the committee has few seats.
The payment systems of \citet{BeckerGrPe26}, which we use throughout, are related to earlier market-based notions such as priceability~\citep{PetersSk20} and Lindahl priceability~\citep{MunagalaShWa22}; in fact, Becker et al.\ showed that core+ is equivalent to the frugal Lindahl priceability of \citet{GolzYa26}.
Representation at the Droop quota has been studied systematically for axioms of the justified representation family by \citet{CaseyEl26}, who showed, for example, that local search PAV with a threshold finds a committee satisfying the Droop version of EJR+ in polynomial time; \citet{Ai26} and \citet{Teh26} gave polynomial-time algorithms for the Droop versions of FJR and of its strengthening FJR+, respectively.
In contrast, our results show that at the Droop quota, finding a committee in the core+, or even one that satisfies BPI, is PLS-complete.
Our work complements the existence result of \citet{BeckerGrPe26} from a computational perspective.

\paragraph{Complexity of local search.}
The class PLS was introduced by \citet{JohnsonPaYa88}, and \citet{SchafferYa91} showed that local max-cut and graph partitioning with swaps are PLS-complete.
For local max-cut, they also showed that from some starting cuts, every sequence of improving flips is exponentially long, and that computing the local optimum returned by the standard local search algorithm from a given cut is PSPACE-complete; \citet{PapadimitriouScYa90} had shown the latter for several PLS-complete problems.
\citet{ElsasserTs11} proved that local max-cut remains PLS-complete for graphs of maximum degree five, and \citet{MonienTs10} proved the other two properties for graphs of maximum degree four (see also the thesis of \citet{Tscheuschner12}).
\citet{MichelSc24} gave a much smaller construction of graphs of maximum degree four in which every sequence of improving flips from a given cut is exponentially long; since their graphs have linearly many vertices, they yield our lower bound of $2^{\Omega(k)}$.
We use these three results in our reductions.
Predicting the outcome of other natural algorithms is also PSPACE-complete, for example, for the Lemke--Howson algorithm for bimatrix games~\citep{GoldbergPaSa13} and for the simplex method with Dantzig's pivot rule~\citep{FearnleySa15}.
PLS-completeness has also been established for many problems in game theory, e.g., for computing a pure Nash equilibrium of a congestion game~\citep{FabrikantPaTa04}.
The local objectives that we encode in \cref{sec:encode} are Boolean valued constraint satisfaction problems with constraints of bounded arity and variables of bounded occurrence, for which the length of local search has also been studied~\citep{KaznatcheevCoJe20,KaznatcheevVa25}; \citet{HeimannHoHo26} recently showed that every sequence of improving flips from a suitable starting assignment can be exponentially long even when every constraint involves at most two variables and every variable occurs in at most two constraints and takes one of five values.
Local search with single swaps is also a classical heuristic for maximizing a monotone submodular function, such as the PAV score, under a cardinality constraint~\citep{NemhauserWoFi78}; as exact local search may take exponential time, such algorithms usually only perform swaps that improve the objective by a factor close to one~\citep{LeeSvVo10}.
Our results concern exact local optima, and hence do not conflict with the approximation guarantees of these algorithms.

\paragraph{Selecting committees and party-approval elections.}
Selecting committees under additional requirements has been studied, for example, under diversity constraints by \citet{BredereckFaIg18}.
Our selection results are reminiscent of results on Nash equilibria: although an equilibrium always exists, deciding whether some equilibrium has a given property is NP-complete~\citep{GilboaZe89,ConitzerSa08}.
Party-approval elections, in which the candidates belong to parties and each voter approves parties rather than individual candidates, were introduced by \citet{BrillGoPe24} as a model for the apportionment of seats based on approval ballots.
They showed that a committee in the core of such an election can be found in polynomial time, whereas computing a PAV committee remains NP-hard; see also the recent work of \citet{GolzYa26}.
\citet[Proposition~6.8]{BeckerGrPe26} observed that their harmonic entropy rule coincides with PAV in such elections.

\section{Preliminaries}\label{sec:prelim}

Let $N = \{1,\dots,n\}$ be the set of voters and $C$ the set of $m$ candidates.
Each voter $i\in N$ approves a set $A_i\subseteq C$, and for a candidate $c$, we let $N_c$ be the set of voters who approve $c$.
A \emph{committee} is a set $W\subseteq C$ of size $k$, where $2\le k<m$.
For a set $X\subseteq C$, let $u_i(X) = |A_i\cap X|$ and $\PAV(X) = \sum_{i\in N} H_{u_i(X)}$, where $H_t = \sum_{a=1}^{t} 1/a$ and $H_0 = 0$.
For a candidate $c$, let $R_c(X) = \sum_{i\in N_c} 1/(u_i(X)+1)$.
If $c\notin X$, then $R_c(X) = \PAV(X\cup\{c\}) - \PAV(X)$ is the increase in the PAV score from adding $c$; if $c\in X$, then $R_c(X)$ is the total payment to $c$ in the uniform payment system defined below.
A committee $W$ satisfies \emph{bounded PAV improvement (BPI)} if $R_c(W)\le n/(k+1)$ for every $c\in C\setminus W$.

Following \citet{BeckerGrPe26}, a \emph{fractional deviation} from a committee $W$ consists of numbers $y_i\ge 0$ for $i\in N$, not all zero, and $z_c\ge 0$ for $c\in C$ such that, for every voter $i$,
\begin{equation}\label{eq:deviation}
\sum_{c\in A_i\setminus W} z_c + \sum_{c\in A_i\cap W} \min\{y_i, z_c\} \ \ge\ (u_i(W)+1)\, y_i .
\end{equation}
Here, $y_i$ is the extent to which voter $i$ participates in the deviation, and $z_c$ is the amount of candidate $c$ that the deviating voters propose.
A committee $W$ is in the \emph{Droop core+} if no fractional deviation from $W$ satisfies $\sum_i y_i > \frac{n}{k+1}\sum_c z_c$.
Note that this inequality is strict, so a deviation with $\sum_i y_i = \frac{n}{k+1}\sum_c z_c$ does not violate the Droop core+; correspondingly, BPI allows $R_c(W) = n/(k+1)$.
Restricting $y$ and $z$ to $\{0,1\}$-vectors yields the ordinary Droop core.

Becker et al.\ reason about deviations by means of payments.
A \emph{payment system} for a committee $W$ assigns each voter $i$ a \emph{reserve} $r_i\ge 0$ and a \emph{payment} $p_{ic}\ge 0$ to each $c\in A_i\cap W$ such that $r_i + \sum_{c\in A_i\cap W}p_{ic} = 1$ and $p_{ic}\le r_i$ for all $c$.
We call the vector $(r_i, p_i)$, consisting of the reserve and the payments of voter $i$, her \emph{distribution}.
For $c\in W$, let $P_c = \sum_{i\in N_c}p_{ic}$ be the \emph{total payment} to $c$, and for $h\in C\setminus W$, let $R_h = \sum_{i\in N_h}r_i$ be the \emph{reserve total} of $h$.
In the \emph{uniform} payment system, every voter $i$ sets her reserve and all of her payments to $1/(u_i(W)+1)$; then $P_c = R_c(W)$ for every $c\in W$, and the reserve total of every $h\notin W$ is $R_h(W)$, which is consistent with our notation.
The following lemma characterizes the Droop core+ by payment systems and relates it to BPI.
Its first statement is the analogue at the Droop quota of a characterization by \citet[Theorem~3.2]{BeckerGrPe26} for larger quotas, where deviations with equality are also ruled out and, correspondingly, reserve totals must be strictly below the quota.

\begin{lemma}\label{lem:bpi}
A committee $W$ is in the Droop core+ if and only if it admits a payment system with $P_c\le n/(k+1)$ for every $c\in W$ and $R_h\le n/(k+1)$ for every $h\in C\setminus W$.
Moreover, every committee in the Droop core+ satisfies BPI, and every committee $W$ that satisfies BPI and has $R_c(W)\le n/(k+1)$ for every $c\in W$ is in the Droop core+.
\end{lemma}

\begin{proof}
Suppose that $R_c(W) > n/(k+1)$ for some $c\notin W$.
Let $z_c = 1$ and $z_{c'} = 0$ for $c'\ne c$, and let $y_i = 1/(u_i(W)+1)$ if $c\in A_i$ and $y_i = 0$ otherwise.
Every voter who approves $c$ satisfies~\eqref{eq:deviation} with equality, so this is a fractional deviation with $\sum_i y_i = R_c(W) > \frac{n}{k+1}\sum_{c'} z_{c'}$, and $W$ is not in the Droop core+.
Hence every committee in the Droop core+ satisfies BPI.

Since $\min\{y_i,z_c\} = y_i - (y_i - z_c)^+$, where $(\cdot)^+ = \max\{\cdot,0\}$, inequality~\eqref{eq:deviation} for a voter $i$ is equivalent to
\begin{equation}\label{eq:deviation2}
\sum_{h\in A_i\setminus W}z_h\ \ge\ y_i + \sum_{c\in A_i\cap W}(y_i - z_c)^+.
\end{equation}
Now consider a payment system as in the statement, a fractional deviation, and a voter $i$.
Multiplying~\eqref{eq:deviation2} by $r_i$ and using $r_i + \sum_c p_{ic} = 1$, we obtain
\[
y_i = r_iy_i + \sum_{c\in A_i\cap W} p_{ic}y_i\ \le\ r_i\sum_{h\in A_i\setminus W}z_h + \sum_{c\in A_i\cap W}\bigl(p_{ic}y_i - r_i(y_i - z_c)^+\bigr) \ \le\ r_i\sum_{h\in A_i\setminus W}z_h + \sum_{c\in A_i\cap W}p_{ic}z_c,
\]
where the last inequality holds because $p_{ic}\le r_i$ implies $p_{ic}y_i - r_i(y_i-z_c)^+\le p_{ic}\min\{y_i,z_c\}$.
Summing over all voters yields $\sum_iy_i\le\sum_{h\notin W}R_hz_h + \sum_{c\in W}P_cz_c\le\frac{n}{k+1}\sum_cz_c$, so $W$ is in the Droop core+.

Conversely, suppose that $W$ admits no payment system as in the statement.
The payment systems for $W$ form a nonempty compact convex set, and so do the vectors $z\ge 0$ with $\sum_c z_c = 1$.
On their product, the function $\sum_{h\notin W}R_hz_h + \sum_{c\in W}P_cz_c$ is bilinear, and for every payment system, its maximum over $z$ is the largest of the values $P_c$ and $R_h$, which exceeds $\frac{n}{k+1}$.
By the minimax theorem~\citep{Neumann28}, there is a vector $z$ such that this function exceeds $\frac{n}{k+1}$ for every payment system.
The function equals $\sum_i\bigl(r_i\sum_{h\in A_i\setminus W}z_h + \sum_{c\in A_i\cap W}p_{ic}z_c\bigr)$, and the distributions of the voters can be chosen independently, so $\sum_i y_i>\frac{n}{k+1}$, where $y_i$ denotes the minimum of $r_i\sum_{h\in A_i\setminus W}z_h + \sum_{c\in A_i\cap W}p_{ic}z_c$ over all distributions $(r_i,p_i)$ of voter $i$.
We claim that $(y,z)$ is a fractional deviation, which shows that $W$ is not in the Droop core+.
For a voter $i$, let $S$ be the set of candidates $c\in A_i\cap W$ with $z_c<y_i$.
The distribution in which voter $i$ divides her unit equally among her reserve and her payments to the candidates in $S$ shows that $y_i\le\bigl(\sum_{h\in A_i\setminus W}z_h + \sum_{c\in S}z_c\bigr)/(|S|+1)$, which can be rearranged to~\eqref{eq:deviation2}.

The last statement follows by considering the uniform payment system.
\end{proof}

A \emph{swap} replaces a member of a committee by a nonmember.
A committee is \emph{locally optimal} if no swap increases its PAV score.
The next lemma is well known; its averaging argument appears in the analyses of PAV and local search PAV by \citet{AzizBrCo17} and \citet{AzizElHu18}.

\begin{lemma}\label{lem:localbpi}
If $R_c(W) > n/(k+1)$ for some $c\notin W$, then some swap that adds $c$ increases the PAV score of $W$.
In particular, every locally optimal committee satisfies BPI.
\end{lemma}

\begin{proof}
Let $X = W\cup\{c\}$.
Removing a candidate from $X$ costs each voter $i$ who approves it exactly $1/u_i(X)$, so the total cost of the $k+1$ possible removals is at most $n$.
Hence some $w\in X$ has removal cost at most $n/(k+1) < R_c(W)$.
Since the removal cost of $c$ is $R_c(W)$, we have $w\ne c$, and replacing $w$ by $c$ increases the PAV score of $W$.
\end{proof}

For a quota $q$, \citet{BeckerGrPe26} define the \emph{harmonic entropy} $\HE_q(W)$ of a committee $W$ as the maximum of $\sum_{i\in N}F(r_i,p_i)$ over all payment systems for $W$ with $P_c\le q$ for every $c\in W$; such a payment system is called \emph{optimal}.
Here, $F$ is the harmonic entropy function of Becker et al., which assigns a number to every probability vector; we give its definition in \cref{sec:short}, where we need it.
Apart from the results of Becker et al.\ stated below and in \cref{sec:short}, we only need that $F$ is concave and symmetric and equals $H_{s-1}$ at the uniform distribution on $s$ entries~\citep[Proposition~5.2]{BeckerGrPe26}.
This implies that $\HE_q(W)\le\PAV(W)$, with equality whenever $R_c(W)\le q$ for every $c\in W$~\citep[Lemma~D.3]{BeckerGrPe26}.
Indeed, since $F$ is concave and symmetric, it is maximized by the uniform distribution, so each voter $i$ contributes at most $H_{u_i(W)}$ to $\HE_q(W)$.
In the uniform payment system, each member $c$ of $W$ receives a total payment of $R_c(W)$; hence, this payment system is allowed exactly when $R_c(W)\le q$ for every $c\in W$, and in that case it attains $\PAV(W)$.
We use the following results of Becker et al., which hold for every rational quota $q$ with $\frac{n}{k+1}<q\le\frac{n}{k}$.
\begin{enumerate}
\item[(B1)] $\HE_q(W)$ can be computed exactly in polynomial time~\citep[Theorem~E.4]{BeckerGrPe26}.
\item[(B2)] If some optimal payment system for $W$ has $R_h\ge q$ for some $h\in C\setminus W$, then some swap increases $\HE_q(W)$ by at least $q-\frac{n}{k+1}$~\citep[Theorems~6.2 and~6.3]{BeckerGrPe26}.
In particular, this conclusion holds if some fractional deviation from $W$ satisfies $\sum_iy_i>q\sum_cz_c$~\citep[Theorem~6.5]{BeckerGrPe26}; indeed, the proof of \cref{lem:bpi} with $\frac{n}{k+1}$ replaced by $q$ shows that then every optimal payment system has $R_h>q$ for some $h\notin W$.
\end{enumerate}

In a search problem, each instance has a set of \emph{solutions}, and the task is to find one of them.
A problem in PLS~\citep{JohnsonPaYa88} is a search problem specified by a set of \emph{feasible solutions} for each instance and by polynomial-time algorithms that, given an instance, produce an initial feasible solution, compute the integer objective value of a feasible solution, and, given a feasible solution, either return a neighboring feasible solution with a larger objective value or report that none exists; the solutions of an instance are its \emph{local optima}, i.e., the feasible solutions with no such neighbor.
A PLS reduction from a search problem $\mathcal{A}$ to a search problem $\mathcal{B}$ consists of two polynomial-time maps: one sends each instance $I$ of $\mathcal{A}$ to an instance $I'$ of $\mathcal{B}$, and the other sends each solution of $I'$ to a solution of $I$.
A search problem is in PLS if it reduces to a problem in PLS, and it is PLS-complete if, in addition, every problem in PLS reduces to it.
Our reductions start from \emph{local max-cut}: given a graph with integer edge weights, find a cut whose weight does not increase when a single vertex is moved to the other side.
This problem is PLS-complete~\citep{SchafferYa91}, even on graphs of maximum degree five~\citep{ElsasserTs11}.
We begin by observing that the problems that we study belong to PLS.

\begin{lemma}\label{lem:member}
Finding a committee in the Droop core+, finding a committee that satisfies BPI, and finding a locally optimal committee are problems in PLS.
\end{lemma}

\begin{proof}
For local optimality, the feasible solutions are the committees, any committee can serve as the initial feasible solution, two committees are neighbors if they differ by a swap, and the objective value of $W$ is the integer $k!\cdot\PAV(W)$; an improving neighbor can be found by checking all $k(m-k)$ swaps.
By \cref{lem:localbpi}, every locally optimal committee satisfies BPI, so finding a committee that satisfies BPI reduces to this problem.

For the Droop core+, we first decide membership by a linear program.
In a fractional deviation, $\sum_c z_c>0$, since otherwise~\eqref{eq:deviation} forces $y_i = 0$ for all $i$; hence we may require $\sum_c z_c = 1$.
Replacing each term $\min\{y_i,z_c\}$ in~\eqref{eq:deviation} by a new nonnegative variable bounded above by $y_i$ and by $z_c$, we obtain a linear program that maximizes $\sum_i y_i$; its optimal value exceeds $n/(k+1)$ if and only if $W$ is not in the Droop core+.
This program has at most $n+m+nk$ variables, all of which lie in $[0,1]$, and its coefficients are integers of absolute value at most $k+1$.
Since the optimum is attained at a vertex, Cramer's rule and Hadamard's inequality (see, e.g., \citep{Schrijver86}) imply that the optimal value is a rational number whose denominator is at most $\Lambda := ((n+m+nk)(k+1))^{n+m+nk}$, which depends only on $n$, $m$, and $k$.
Thus, if $W$ is not in the Droop core+, the optimal value is at least $\frac{n}{k+1} + \frac{1}{(k+1)\Lambda}$.

Let $\delta = 1/(2(k+1)\Lambda)$ and $q = \frac{n}{k+1} + \delta$; since $\Lambda\ge k$, we have $\frac{n}{k+1}<q\le \frac{n}{k}$.
We keep the feasible solutions and neighbors from above, and assign every committee in the Droop core+ the objective value $\lfloor nk/\delta\rfloor + 1$ and every other committee $W$ the value $\lfloor \HE_q(W)/\delta\rfloor$, which is smaller because $\HE_q(W)\le \PAV(W)\le nk$.
These values can be computed in polynomial time by the linear program above and (B1).
If $W$ is not in the Droop core+, it admits a fractional deviation with $\sum_c z_c = 1$ and $\sum_i y_i\ge \frac{n}{k+1}+2\delta > q$, so by (B2), some swap increases $\HE_q$ by at least $\delta$ and therefore increases the objective value.
Hence, every local optimum is in the Droop core+.
\end{proof}

\section{Committees with One Empty Slot}\label{sec:slots}

For our hardness results, we partition the candidates into $k+1$ \emph{slots}.
Each slot is either \emph{binary}, containing a \emph{positive} and a \emph{negative} candidate, or \emph{single}, containing one candidate.
A \emph{full set} is a set consisting of one candidate from each slot.
A committee is \emph{proper} if it contains at most one candidate from each slot; since it has $k$ members, it then has exactly one \emph{empty} slot.
For a full set $T$ and a slot $h$, we write $T-h$ for the proper committee obtained from $T$ by removing its candidate in slot $h$.
The following identity expresses the comparison with the Droop quota in terms of the PAV scores of proper committees.

\begin{lemma}\label{lem:mean}
Suppose that every voter approves at least one candidate in every full set.
Let $T$ be a full set, $j$ a slot, and $c$ the candidate of $T$ in slot $j$.
Then
\[
R_c(T-j) - \frac{n}{k+1} = \frac{1}{k+1}\sum_{h} \PAV(T-h) - \PAV(T-j),
\]
where the sum is over all $k+1$ slots $h$.
\end{lemma}

\begin{proof}
Each voter $i$ satisfies $u_i(T)\ge 1$ and loses $1/u_i(T)$ whenever one of her $u_i(T)$ approved candidates in $T$ is removed.
Hence $\sum_h (\PAV(T) - \PAV(T-h)) = n$, i.e., $\PAV(T) = \frac{1}{k+1}\bigl(n + \sum_h \PAV(T-h)\bigr)$.
The claim follows since $R_c(T-j) = \PAV(T) - \PAV(T-j)$.
\end{proof}

Next, we show that a simple set of additional voters rules out all committees that are not proper.
For a set $X$ of candidates and a slot $h$, let $a_h(X)$ denote the number of candidates of $X$ in slot $h$.

\begin{lemma}\label{lem:pairs}
Consider an election with $n_0$ voters whose candidates are partitioned into $k+1$ slots as above.
For each pair of slots, add $\gamma = 12n_0+1$ voters who approve exactly the candidates in these two slots.
In the resulting election, the following statements hold.
\begin{enumerate}
\item[(a)] For every committee $W$ and every candidate $c$ whose slot contains a member of $W$, we have $R_c(W) < n/(k+1)$.
\item[(b)] For every committee $W$ that is not proper, some candidate $c$ satisfies $R_c(W) \ge \frac{n}{k+1} + \frac{1}{3}$; in particular, $W$ violates BPI.
\item[(c)] The added voters contribute the same amount to the PAV score of every proper committee.
\item[(d)] Every swap from a proper committee to a committee that is not proper decreases the PAV score.
\end{enumerate}
\end{lemma}

\begin{proof}
The number of voters is now $n = n_0 + \gamma k(k+1)/2$, so $\frac{n}{k+1} = \frac{n_0}{k+1} + \frac{\gamma k}{2}$.
Fix a committee $W$ and write $a_h = a_h(W)$.
An added voter for the pair $\{h,h'\}$ has utility $a_h + a_{h'}$.

(a) Let $c$ be in slot $h$, where $a_h\ge 1$.
The added voters approving $c$ contribute $\sum_{h'\ne h}\gamma/(1 + a_h + a_{h'})$ to $R_c(W)$.
Each term is at most $\gamma/2$, and some term is at most $\gamma/3$: either $a_{h'}\ge 1$ for some $h'\ne h$, or $a_h = k\ge 2$.
Since each of the original voters contributes at most $1$, we obtain $R_c(W)\le n_0 + \gamma(\frac{k}{2} - \frac{1}{6}) < \frac{n}{k+1}$, where the last inequality holds because $\gamma > 6n_0$.

(b) Since $W$ has $k$ members in $k+1$ slots of size at most two and some slot contains two members, the number $\ell$ of empty slots is at least two; then $\ell-1$ slots contain two members and $k+2-2\ell$ slots contain one.
For a candidate $c$ in an empty slot, the added voters contribute $\gamma\bigl((\ell-1) + \frac{k+2-2\ell}{2} + \frac{\ell-1}{3}\bigr) = \gamma\bigl(\frac{k}{2} + \frac{\ell-1}{3}\bigr)$ to $R_c(W)$.
Hence $R_c(W) - \frac{n}{k+1} \ge \frac{\gamma(\ell-1)}{3} - \frac{n_0}{k+1} \ge \frac{\gamma}{3} - n_0 \ge \frac13$.

(c) In a proper committee, both slots of a pair are occupied unless one of them is empty, so the added voters contribute $\gamma\bigl(\frac{3}{2}\binom{k}{2} + k\bigr)$.

(d) A swap from a proper committee with empty slot $j$ to a committee that is not proper removes a candidate from some slot $h$ and adds a candidate to an occupied slot $h'\notin\{h,j\}$.
For the added voters, the pair $\{j,h\}$ loses $\gamma$, the pair $\{j,h'\}$ gains $\gamma/2$, and the pair $\{h,h'\}$ is unaffected; for each of the $k-2$ remaining slots $h''$, the pair $\{h,h''\}$ loses $\gamma/2$ and the pair $\{h',h''\}$ gains $\gamma/3$.
The total loss of $\gamma/2 + (k-2)\gamma/6 = \gamma(k+1)/6$ exceeds $n_0$, whereas each of the original voters gains at most $1$, since a swap increases her utility by at most one.
\end{proof}

Our main technical lemma states that the PAV scores of proper committees can be prescribed.
We defer its proof to \cref{sec:realize}.

\begin{lemma}\label{lem:realize}
Let $r\ge 1$ be a fixed integer, and suppose that each proper committee $W$ is assigned an integer $g(W)$ with $|g(W)|\le M$, where $M\ge 1$ is an integer.
Suppose further that, for each slot $j$, the restriction of $g$ to proper committees with empty slot $j$ is given as a sum of integer-valued functions, each of which depends only on the candidates that a committee contains in at most $r$ binary slots and is given by its table of values.
If $k > 2r + \log_2 M$, then one can construct, in time polynomial in $k$ and the size of the tables, an election on these candidates in which every voter approves all candidates of at least one slot and $\PAV(W) = \kappa + \lambda\, g(W)$ for every proper committee $W$, where $\kappa$ and $\lambda>0$ do not depend on $W$.
\end{lemma}

We briefly explain the idea behind \cref{lem:realize}.
A ballot that approves all candidates of a set of slots, together with candidates of prescribed signs in a few binary slots, contributes to the PAV score of a proper committee an amount that depends only on whether the empty slot belongs to this set and on how many of the prescribed signs agree with those of the committee.
By taking finite differences of harmonic numbers over the prescribed signs, we can combine a few such ballots so that, up to an additive constant, their total contribution to the PAV score of a proper committee is $(k+1)\,r!/p$ times the product of its signs in a few binary slots if its empty slot is a given slot, and zero otherwise; here, $p$ can be any integer with $2\le p\le k+1-r$.
Since the values of $g$ may be exponentially large, we cannot simply take exponentially many copies of these ballots.
Instead, we let $P = \operatorname{lcm}(1,\dots,k+1-r)$ and use the fact that every fraction $a/P$ with $|a|<P$ is a sum of fractions $\zeta/p$, where $p$ ranges over the largest prime powers dividing $P$ and the integers $\zeta$ are polynomially bounded; for example, $P = 60$ gives the prime powers $4$, $3$, and $5$, and $\frac{1}{60} = -\frac14+\frac23-\frac25$.
Hence the large values of $g$ affect only the exponentially small scaling factor $\lambda = (k+1)\,r!\,2^r/P$, and not the number of voters.

Combining the lemmas of this section yields the following criterion, on which all of our hardness results rely.

\begin{lemma}\label{lem:criterion}
Consider an election in which every voter approves all candidates of at least one slot and $\PAV(W) = \kappa + \lambda\, g(W)$ for every proper committee $W$, where $\lambda>0$ and the scores $g(W)$ are integers.
After the voters of \cref{lem:pairs} are added, the PAV scores of proper committees are still of this form with the same $\lambda$ and $g$ (and a different $\kappa$), and the following statements hold.
\begin{enumerate}
\item[(i)] A committee $W$ satisfies BPI if and only if it is in the Droop core+, and this holds if and only if $W$ is proper and
\begin{equation}\label{eq:average}
g(W) \ \ge\ \frac{1}{k+1}\sum_h g(T-h) \quad \text{for every full set } T\supseteq W.
\end{equation}
\item[(ii)] For every $q\ge n/(k+1)$, we have $\HE_q(W) = \PAV(W)$ for every committee $W$.
\item[(iii)] Every swap that increases the PAV score of a proper committee $W$ leads to a proper committee $W'$ with $g(W') > g(W)$.
\end{enumerate}
\end{lemma}

\begin{proof}
The form of the PAV scores follows from \cref{lem:pairs}(c).
Moreover, every voter approves all candidates of some slot, so \cref{lem:mean} applies.

(i) By \cref{lem:pairs}(b), a committee that is not proper violates BPI and hence, by \cref{lem:bpi}, is not in the Droop core+.
Let $W$ be a proper committee.
By \cref{lem:pairs}(a), $R_c(W) < n/(k+1)$ for all candidates $c$ outside the empty slot, including the members of $W$.
For a candidate $c$ in the empty slot, $T = W\cup\{c\}$ is a full set, and \cref{lem:mean} gives $R_c(W) - \frac{n}{k+1} = \frac{\lambda}{k+1}\bigl(\sum_h g(T-h) - (k+1)\,g(W)\bigr)$.
Hence $W$ satisfies BPI if and only if~\eqref{eq:average} holds, and by \cref{lem:bpi}, this is also equivalent to $W$ being in the Droop core+.

(ii) This follows from \cref{lem:pairs}(a) and the property of harmonic entropy stated in \cref{sec:prelim}.

(iii) This follows from \cref{lem:pairs}(d) and $\lambda>0$.
\end{proof}

\section{Encoding Local Objectives}\label{sec:encode}

We now use the lemmas of \cref{sec:slots} to encode local search problems into committee elections.
Let $V$ be a finite set of \emph{variables}.
A \emph{local objective} on $V$ is a function $f\colon\{-1,1\}^V\to\mathbb{Z}$ of the form $f = \sum_t f_t$, where each function $f_t$ depends only on the variables in a set $S_t$ of at most three variables and is given by its table of integer values, and every variable belongs to at most five of the sets $S_t$.
For an assignment $x\in\{-1,1\}^V$ and a variable $v$, let $x^v$ be obtained from $x$ by flipping the sign of $v$, and let $\Delta_v(x) = f(x^v) - f(x)$.
A flip of $v$ is \emph{improving} if $\Delta_v(x)>0$, and $x$ is \emph{locally optimal} if no flip is improving.
Our main example is local max-cut: if $G = (V,E)$ is a graph of maximum degree five with integer edge weights $w_e$, which may be negative, then a cut is an assignment $x$, and its weight $f(x) = \sum w_e$, where the sum is over all edges $e = \{v,v'\}$ with $x_v\ne x_{v'}$, is a local objective with one function $f_t$ for each edge.

Let $\|f\| = \sum_t\max_x|f_t(x)|$, and for distinct variables $v$ and $v'$, let $M_{vv'} = 4\sum\max_x|f_t(x)|$, where the sum is over all $t$ with $\{v,v'\}\subseteq S_t$.
Since $\Delta_{v'}(x) = \sum_{t:\,v'\in S_t}\bigl(f_t(x^{v'}) - f_t(x)\bigr)$ and flipping $v$ changes only the terms with $v\in S_t$, each by at most $4\max_x|f_t(x)|$, we have
\begin{equation}\label{eq:interaction}
|\Delta_{v'}(x^v) - \Delta_{v'}(x)|\le M_{vv'}\quad\text{for every assignment $x$ and all distinct variables $v$ and $v'$.}
\end{equation}

Given $f$, we use $2|V|$ binary slots, namely a \emph{first} and a \emph{second} slot for each variable, together with a single slot $o$ and $k-2|V|\ge 1$ further single slots; the value of $k$ is specified later.
For a proper committee $W$, we read off an assignment $x(W)$: for each variable $v$, the sign $x(W)_v$ is the sign of the member of $W$ in the first slot of $v$ if this slot is occupied, and in the second slot of $v$ otherwise.
A variable $v$ is \emph{in conflict} in $W$ if both slots of $v$ contain members of $W$ with different signs.
Let $U(W)$ be the set of such variables, and call $W$ \emph{consistent} if $U(W) = \emptyset$.
For an assignment $x$ and a set $U\subseteq V$, let
\[
L(x,U) = f(x) - \sum_{v\in U}\max\{0, -\Delta_v(x)\} - \sum_{\{v,v'\}\subseteq U}M_{vv'},
\]
where the last sum is over all pairs of distinct variables in $U$.
We assign each proper committee $W$ the integer score
\[
g(W) = 2k^3\, L\bigl(x(W),U(W)\bigr) - k^2\,|U(W)| + b(W),
\]
where the \emph{bonus} $b(W)$ equals $1$ if the empty slot of $W$ is $o$, equals $k$ if the empty slot is a slot of a variable $v$ with $\Delta_v(x(W))>0$, and equals $0$ otherwise.
For a consistent committee $W$, the first term equals $2k^3 f(x(W))$; by the next lemma, if $v$ is the only variable in conflict, then $L$ equals the smaller of the two objective values obtained by resolving the conflict.
The bonus rewards the empty slot $o$, as well as moving the empty slot to a variable with an improving flip.
The coefficients $2k^3$ and $k^2$ ensure that, in the comparisons below, the objective value takes precedence over the number of conflicts, which in turn takes precedence over the bonus.
We first show that resolving a conflict never decreases $L$.

\begin{lemma}\label{lem:resolve}
For every assignment $x$, every set $U\subseteq V$, and every $v\in U$, we have $L(x,U\setminus\{v\})\ge L(x,U)$ and $L(x^v,U\setminus\{v\})\ge L(x,U)$.
Moreover, $L(x,\{v\}) = \min\{f(x), f(x^v)\}$.
\end{lemma}

\begin{proof}
The first inequality holds because removing $v$ from $U$ only removes nonpositive terms.
For the second, flipping $v$ and removing it from $U$ changes $f(x) - \max\{0,-\Delta_v(x)\}$ by $\Delta_v(x) + \max\{0,-\Delta_v(x)\}\ge 0$.
For each $v'\in U\setminus\{v\}$, flipping $v$ changes $\Delta_{v'}$ by at most $M_{vv'}$ by~\eqref{eq:interaction}; the resulting increase of at most $M_{vv'}$ in the term $\max\{0,-\Delta_{v'}\}$ is offset by the removal of the term $M_{vv'}$.
Finally, $L(x,\{v\}) = f(x) - \max\{0,-\Delta_v(x)\} = \min\{f(x), f(x)+\Delta_v(x)\}$.
\end{proof}

We now determine which proper committees satisfy~\eqref{eq:average}.

\begin{lemma}\label{lem:pass}
A proper committee $W$ satisfies~\eqref{eq:average} if and only if $W$ is consistent, its empty slot is $o$, and $x(W)$ is locally optimal.
\end{lemma}

\begin{proof}
Let $j$ be the empty slot of $W$, $x = x(W)$, and $U = U(W)$.
Let $T_0$ be the full set obtained by adding to $W$ the candidate in slot $j$ whose sign equals that of the member of $W$ in the other slot of the same variable if $j$ is binary, and the candidate in slot $j$ if $j$ is single.
For each slot $h$, the committee $T_0 - h$ has assignment $x$ and conflict set $U$, unless $h$ is one of the $2|U|$ slots of a variable $v\in U$, in which case its assignment is $x$ or $x^v$ and its conflict set is $U\setminus\{v\}$.

Suppose first that $U\ne\emptyset$.
By \cref{lem:resolve}, $L$ does not decrease from $W$ to any $T_0 - h$, the term $-k^2|U|$ increases by $k^2$ for at least two slots $h$, and the bonus decreases by at most $k$ for each of the $k$ slots $h\ne j$.
Hence $\sum_h g(T_0-h) - (k+1)g(W)\ge 2k^2 - k^2>0$, so $W$ violates~\eqref{eq:average}.

Suppose next that $W$ is consistent and $b(W)\le 1$.
All committees $T_0-h$ are consistent with assignment $x$, so $g(T_0-h) - g(W) = b(T_0-h) - b(W)$, and the bonuses $b(T_0-h)$ sum to $1 + 2k\,|\{v\in V: \Delta_v(x)>0\}|$.
If $x$ is not locally optimal, this sum is at least $2k+1 > (k+1)\,b(W)$, so $W$ violates~\eqref{eq:average}.
If $x$ is locally optimal and $j\ne o$, then $b(W) = 0$ and the sum is $1$, so again $W$ violates~\eqref{eq:average}.
If $x$ is locally optimal and $j = o$, then $T_0$ is the only full set containing $W$, and the sum is $1 < (k+1)\,b(W)$, so $W$ satisfies~\eqref{eq:average}.

Suppose finally that $W$ is consistent and $b(W) = k$, i.e., $j$ is a slot of a variable $v$ with $\Delta_v(x) > 0$.
Let $T_1$ be the full set obtained by adding to $W$ the candidate in slot $j$ whose sign differs from that of the member of $W$ in the other slot $h_1$ of $v$.
Then $T_1 - j = W$, and $T_1 - h_1$ is consistent with assignment $x^v$, so $g(T_1-h_1)\ge 2k^3 f(x^v) \ge g(W) + 2k^3 - k$ by integrality.
Each of the remaining $k-1$ committees $T_1-h$ has conflict set $\{v\}$ and, by \cref{lem:resolve}, $L = \min\{f(x),f(x^v)\} = f(x)$; hence $g(T_1-h)\ge g(W) - k^2 - k$.
Therefore $\sum_h g(T_1-h) - (k+1)g(W) \ge 2k^3 - k - (k-1)(k^2+k) = k^3 > 0$, and $W$ violates~\eqref{eq:average}.
\end{proof}

Next, we show that improving swaps from consistent committees follow improving flips.

\begin{lemma}\label{lem:swaps}
Let $W$ be a consistent proper committee with assignment $x$, and let $W'$ be a proper committee obtained from $W$ by a swap such that $g(W') > g(W)$.
Then $W'$ is consistent, and its assignment is either $x$ or $x^v$ for a variable $v$ with $\Delta_v(x)>0$.
\end{lemma}

\begin{proof}
A swap between proper committees either replaces the member in an occupied binary slot by the other candidate of that slot, or fills the empty slot and empties another slot.
Suppose that $W'$ has a conflict.
Since $W$ is consistent and emptying a slot cannot create a conflict, $W'$ has exactly one variable $v$ in conflict, and one of the two slots of $v$ still contains the member of $W$ with sign $x_v$.
Thus the assignment of $W'$ is $x$ or $x^v$, and by \cref{lem:resolve}, $L(x(W'),\{v\}) = \min\{f(x),f(x^v)\}\le f(x)$.
It follows that $g(W') - g(W)\le -k^2 + k < 0$, a contradiction.

Hence $W'$ is consistent.
Suppose that its assignment differs from $x$ in the sign of a variable $v$.
Since $W'$ is consistent, this is possible only if the empty slots of $W$ and $W'$ are both slots of $v$ (either the swap changes the sign in the only occupied slot of $v$, or it fills one slot of $v$ with a candidate of sign $-x_v$ and empties the other).
Then the assignment of $W'$ is $x^v$, and the bonuses of $W$ and $W'$ are $k$ or $0$ according to whether $\Delta_v(x)>0$ or $\Delta_v(x^v) = -\Delta_v(x) > 0$, respectively.
Hence $g(W') - g(W) = 2k^3\Delta_v(x) + b(W') - b(W)$, which is negative if $\Delta_v(x)<0$ and zero if $\Delta_v(x) = 0$.
Therefore $\Delta_v(x) > 0$.
\end{proof}

\Cref{lem:swaps} has a natural counterpart: every improving flip can be carried out by three swaps, each of which increases $g$ and hence the PAV score.
Let $W$ be a consistent proper committee with empty slot $o$ and assignment $x$, and let $v$ be a variable with $\Delta_v(x)>0$.
First, replacing the member of the first slot of $v$ by the candidate of $o$ moves the empty slot to $v$ and raises the bonus from $1$ to $k$.
Second, replacing the member of the second slot of $v$ by the candidate of sign $-x_v$ in the first slot changes the assignment to $x^v$, which increases $g$ by $2k^3\Delta_v(x)-k>0$.
Third, replacing the candidate of $o$ by the candidate of sign $-x_v$ in the second slot moves the empty slot back to $o$ and raises the bonus from $0$ to $1$.
Thus the bonus leads local search to the variables with improving flips, and by \cref{lem:swaps}, every improving swap from a consistent proper committee that changes the assignment carries out an improving flip.

We are now ready to state the properties of our encoding.

\begin{proposition}\label{prop:encode}
Given a local objective $f$ on a set $V$ of variables, one can construct in polynomial time an election with unweighted voters, a committee size $k$ with $2|V|+1\le k = O(|V| + \log(\|f\|+1))$, and at most $2k$ candidates, whose candidates are partitioned into slots as above, such that the following statements hold.
\begin{enumerate}
\item[(i)] A committee satisfies BPI if and only if it is in the Droop core+, which holds if and only if it is locally optimal, which in turn holds if and only if it is a consistent proper committee $W$ with empty slot $o$ such that $x(W)$ is locally optimal for $f$.
For every locally optimal assignment $x$, exactly one such committee $W$ has $x(W) = x$.
\item[(ii)] Every swap that increases the PAV score of a consistent proper committee $W$ leads to a consistent proper committee $W'$ such that $x(W')$ is either $x(W)$ or $x(W)^v$ for a variable $v$ with $\Delta_v(x(W))>0$.
\item[(iii)] For every $q\ge n/(k+1)$, we have $\HE_q(W) = \PAV(W)$ for every committee $W$.
\end{enumerate}
\end{proposition}

\begin{proof}
Let $k$ be the smallest integer with $k\ge 2|V|+1$ and $k > 24 + \log_2\bigl(40k^3(\|f\|+1)\bigr)$.
Such a $k$ can be found by trying $k = 2|V|+1, 2|V|+2,\dots$ in turn; since the right-hand side of the latter inequality grows only logarithmically in $k$, we have $k = O(|V| + \log(\|f\|+1))$.
Construct the slots and the scores $g$ as above.
For every assignment $x$, we have $|f(x)|\le\|f\|$, and since each set $S_t$ contains at most three variables and at most three pairs of variables, we have $\sum_v|\Delta_v(x)|\le 6\|f\|$ and $\sum_{\{v,v'\}}M_{vv'}\le 12\|f\|$.
Hence every score satisfies $|g(W)|\le 38k^3\|f\| + k^2|V| + k\le 40k^3(\|f\|+1)$.

For a fixed empty slot, each sign $x(W)_v$ is the sign in a fixed slot, whether $v$ is in conflict depends only on the two slots of $v$, and $\Delta_v(x(W))$ depends only on the signs of $v$ and of the at most ten other variables that share a set $S_t$ with $v$.
Hence, $g$ is a sum of polynomially many integer-valued functions, each depending on at most twelve binary slots: the function $f_t$ depends on at most three slots, the term $\max\{0,-\Delta_v\}$ for a variable $v$ in conflict depends on the two slots of $v$ and one slot of each of at most ten other variables, the term $M_{vv'}$ for a pair $\{v,v'\}\subseteq U(W)$ depends on four slots, the term $k^2$ for a variable in conflict depends on two slots, and the bonus depends on at most eleven slots.
Therefore, \cref{lem:realize} with $r = 12$ and $M = 40k^3(\|f\|+1)$ yields an election as in \cref{lem:criterion}, and we add the voters of \cref{lem:pairs}.
The resulting election has $k+1+2|V|\le 2k$ candidates, and the construction takes polynomial time.

(i) By \cref{lem:criterion}(i) and \cref{lem:pass}, a committee is in the Droop core+ if and only if it satisfies BPI, which holds if and only if it is a consistent proper committee $W$ with empty slot $o$ such that $x(W)$ is locally optimal.
By \cref{lem:localbpi}, every locally optimal committee has this form.
Conversely, let $W$ be such a committee, and suppose that some swap increases its PAV score.
By \cref{lem:criterion}(iii) and \cref{lem:swaps}, and since no flip from $x(W)$ is improving, the swap leads to a consistent proper committee $W'$ with assignment $x(W)$ and $g(W') > g(W)$, i.e., $b(W') > b(W) = 1$.
However, $b(W') = k$ would require a variable with an improving flip, a contradiction.
Finally, for every assignment $x$, exactly one consistent proper committee with empty slot $o$ has assignment $x$, namely the committee that contains the candidate of sign $x_v$ in both slots of each variable $v$ and the candidates of all single slots other than $o$.

(ii) This follows from \cref{lem:criterion}(iii) and \cref{lem:swaps}.

(iii) This is \cref{lem:criterion}(ii).
\end{proof}

\section{Finding Committees in the Droop Core+}\label{sec:find}

We are now ready to prove our main result.

\begin{theorem}\label{thm:pls}
Finding a committee in the Droop core+, finding a committee that satisfies BPI, and finding a locally optimal committee are PLS-complete, even for elections with unweighted, explicitly listed ballots and at most $2k$ candidates.
\end{theorem}

\begin{proof}
Membership in PLS is \cref{lem:member}.
For hardness, we reduce from local max-cut on graphs of maximum degree five~\citep{ElsasserTs11}.
Given such a graph, its cut weight is a local objective, so we can construct the election of \cref{prop:encode}.
By \cref{prop:encode}(i), the three problems have the same solutions in this election, and each solution $W$ yields the locally optimal cut $x(W)$.
Since the construction takes polynomial time, this is a PLS reduction.
\end{proof}

Since $\HE_q$ and the PAV score coincide on all committees of the elections in \cref{prop:encode} for every $q\ge n/(k+1)$, the proof of \cref{thm:pls} also shows that finding a committee that cannot be improved by a single swap with respect to $\HE_q$ is PLS-hard for every quota $q$ with $\frac{n}{k+1}\le q\le\frac{n}{k}$.
At the Hare quota, this stands in contrast to the polynomial-time algorithm of \citet{BeckerGrPe26}, which stops as soon as it reaches a committee in the Hare core+ rather than at a local optimum.
Moreover, \cref{thm:pls} implies that the running time of the approximation algorithm of \citet{BeckerGrPe26} cannot be improved to a polynomial in the input size and $\log(1/\varepsilon)$.

\begin{corollary}\label{cor:approx}
Unless every problem in PLS can be solved in polynomial time, no algorithm can, given an election and a rational $\varepsilon\in(0,1)$, compute in time polynomial in the input size and $\log(1/\varepsilon)$ a committee $W$ such that no fractional deviation from $W$ satisfies $\sum_i y_i > (1+\varepsilon)\frac{n}{k+1}\sum_c z_c$.
\end{corollary}

\begin{proof}
Let $\varepsilon = (k+1)/(2n\operatorname{lcm}(1,\dots,k+1))$; since $\operatorname{lcm}(1,\dots,k+1) = e^{(1+o(1))(k+1)}$ by the prime number theorem, $\log(1/\varepsilon) = O(k + \log n)$ is polynomial in the input size.
Let $W$ be a committee as in the statement, and let $c\notin W$.
The deviation in the proof of \cref{lem:bpi} shows that $R_c(W)\le (1+\varepsilon)\frac{n}{k+1} = \frac{n}{k+1}+\frac{1}{2\operatorname{lcm}(1,\dots,k+1)}$.
Every voter approving $c$ approves at most $k$ members of $W$, so $R_c(W)$ is an integer multiple of $1/\operatorname{lcm}(1,\dots,k+1)$, and so is $\frac{n}{k+1}$.
Hence $R_c(W)\le\frac{n}{k+1}$, i.e., $W$ satisfies BPI.
Since finding a committee that satisfies BPI is PLS-complete by \cref{thm:pls}, the corollary follows.
\end{proof}

The proof of \cref{cor:approx} uses that a violation of BPI is at least $1/\operatorname{lcm}(1,\dots,k+1)$, and in our elections, violations can indeed be exponentially small.
For instance, let $x$ be a locally optimal cut, and let $W$ be a consistent proper committee with assignment $x$ whose empty slot is a single slot other than $o$.
For the full set $T$ obtained by adding the candidate $c$ of this slot to $W$, all committees $T-h$ have assignment $x$ and bonus $0$, except that $T-o$ has bonus $1$.
Hence \cref{lem:mean} shows that $R_c(W) = \frac{n}{k+1}+\frac{\lambda}{k+1}$, where $\lambda = (k+1)\,r!\,2^r/P = 2^{-\Omega(k)}$ by the construction in \cref{sec:realize}.

We now turn to the length of local search.

\begin{theorem}\label{thm:long}
For every positive integer $t$, there exist an election with $k = \Theta(t)$, at most $2k$ candidates, and $k^{O(1)}$ unweighted voters, together with a committee $W_0$, such that every sequence of swaps that starts from $W_0$, increases the PAV score in each step, and ends at a committee satisfying BPI consists of $2^{\Omega(k)}$ swaps.
The same holds if the PAV score is replaced by $\HE_q$ for any $q\ge n/(k+1)$.
Moreover, in this election, the committees that satisfy BPI are exactly the committees in the Droop core+ and exactly the locally optimal committees.
\end{theorem}

\begin{proof}
Building on the work of \citet{MonienTs10}, \citet[Theorem~2.1]{MichelSc24} constructed, for every $t$, a graph with $8t+4$ vertices, maximum degree four, and integer edge weights of absolute value at most $2\cdot 8^{t+1}$, together with a cut $\hat{x}$ such that every sequence of improving flips that starts from $\hat{x}$ and ends at a locally optimal cut has length $\Omega(3^t)$.
Apply \cref{prop:encode} to the cut weight of this graph.
Since $\log(\|f\|+1) = O(t)$, we have $k = \Theta(t)$, and the number of voters is polynomial in $k$.
Let $W_0$ be the consistent proper committee with assignment $\hat{x}$ and empty slot $o$.
By \cref{prop:encode}(ii), every committee along a sequence of improving swaps from $W_0$ is a consistent proper committee, and once consecutive repetitions are deleted, their cuts form a sequence of improving flips from $\hat{x}$.
By \cref{prop:encode}(i), no committee in the sequence satisfies BPI before its cut is locally optimal, which requires $\Omega(3^t) = 2^{\Omega(k)}$ flips and therefore at least as many swaps.
The statement for $\HE_q$ follows from \cref{prop:encode}(iii), since $\HE_q$ and the PAV score coincide on all committees of this election, and the last statement is part of \cref{prop:encode}(i).
\end{proof}

Since every maximal sequence of improving swaps ends at a locally optimal committee, \cref{thm:long} implies that local search starting from $W_0$ takes $2^{\Omega(k)}$ swaps, whichever improving swap is chosen in each step.
This bound is tight up to the constant in the exponent: the election has at most $2k$ candidates and hence at most $\binom{2k}{k}\le 4^k$ committees, and a sequence of improving swaps never visits a committee twice.

\subsection{Standard Starting Committees}\label{subsec:starts}

The committee $W_0$ in \cref{thm:long} is tailored to the lower bound, whereas in practice local search is often started from the outcome of a simple rule.
\emph{Approval voting (AV)} selects $k$ candidates with the largest numbers of approvals.
\emph{Sequential PAV} starts from the empty set and repeatedly adds a candidate that maximizes the PAV score of the enlarged set, until $k$ candidates are selected.
\emph{Reverse sequential PAV} starts from the set of all candidates and repeatedly removes a candidate that maximizes the PAV score of the remaining set, until $k$ candidates remain.
The following lemma shows that our elections can be modified so that these rules return committees of our choice.

\begin{lemma}\label{lem:favor}
Let $f$ be a local objective on $V$, and let $\hat{x}\in\{-1,1\}^V$.
One can add polynomially many voters to the election of \cref{prop:encode} before the voters of \cref{lem:pairs} are added, in such a way that \cref{prop:encode} remains valid and the following statements hold for any tie-breaking.
\begin{enumerate}
\item[(a)] AV and sequential PAV return consistent proper committees with assignment $\hat{x}$.
\item[(b)] Reverse sequential PAV returns a consistent proper committee whose assignment is either $-\hat{x}$ or $(-\hat{x})^v$ for a variable $v$ with $\Delta_v(-\hat{x})>0$.
\end{enumerate}
\end{lemma}

We sketch the idea here.
We add polynomially many voters who favor the signs of $\hat{x}$.
Each of them approves one candidate of some slot together with all candidates of one or two further slots.
We choose their multiplicities so that their total contribution to the PAV score of a set $X$ consists of two parts.
The first part depends only on the numbers of candidates of $X$ in the slots, up to a permutation of the slots, and is therefore the same for all proper committees.
The second part is a weighted sum of terms $\phi(a,a') = 3/(1+a+a') - 1/(1+a) - 1/(1+a')$, where $a$ and $a'$ are the numbers of candidates of $X$ in two slots.
Since $\phi(0,1) = \phi(1,1) = 0$, the second part vanishes on proper committees and full sets, so \cref{prop:encode} remains valid.
On the other hand, since $\phi(0,0) = 1$, AV and sequential PAV select the candidates with the favored signs, and since $\phi(1,2)$ and $\phi(2,2)$ are negative, reverse sequential PAV removes them.
The full proof is given in \cref{app:starts}.
Using \cref{lem:favor}, we can strengthen \cref{thm:long} as follows.

\begin{theorem}\label{thm:starts}
The election in \cref{thm:long} can be chosen so that the statement holds for every committee $W_0$ returned by AV, by sequential PAV, or by reverse sequential PAV, with any tie-breaking.
\end{theorem}

\begin{proof}
Let $G$ and $\hat{x}$ be as in the proof of \cref{thm:long}, and apply \cref{lem:favor} to the cut weight $f$ of $G$ and $\hat{x}$.
By \cref{lem:favor}, each of the three rules returns a consistent proper committee whose cut is $\hat{x}$, $-\hat{x}$, or $(-\hat{x})^v$ for a vertex $v$ with $\Delta_v(-\hat{x})>0$.
As in the proof of \cref{thm:long}, the cuts along any sequence of improving swaps from such a committee form a sequence of improving flips, and no committee satisfies BPI before its cut is locally optimal.
Since $f(-x) = f(x)$ and $\Delta_v(-x) = \Delta_v(x)$ for all cuts $x$ and vertices $v$, negating the cuts turns improving flips from $\hat{x}$ into improving flips from $-\hat{x}$, and a sequence of improving flips from $(-\hat{x})^v$ can be extended by flipping $v$ first.
Hence every sequence of improving flips that starts from one of these cuts and ends at a locally optimal cut has length $\Omega(3^t) - 1 = 2^{\Omega(k)}$.
\end{proof}

\section{Selecting Committees and Predicting Local Search}\label{sec:select}

In this section, we consider two tasks beyond finding some committee in the Droop core+.
We begin with the question of which candidates can belong to such a committee.

\begin{theorem}\label{thm:select}
Let $\mathcal{P}$ be any of the following properties of a committee: being in the Droop core+, satisfying BPI, or being locally optimal.
Given an election and a candidate $c$,
\begin{enumerate}
\item[(a)] deciding whether some committee with property $\mathcal{P}$ contains $c$ is NP-complete;
\item[(b)] deciding whether every committee with property $\mathcal{P}$ contains $c$ is coNP-complete;
\item[(c)] counting the committees with property $\mathcal{P}$ that contain $c$ is \#P-complete under parsimonious reductions;
\item[(d)] counting all committees with property $\mathcal{P}$ is \#P-complete under polynomial-time Turing reductions.
\end{enumerate}
\end{theorem}

Membership in the respective classes is immediate, since each property can be checked in polynomial time: BPI and local optimality directly, and membership in the Droop core+ by the linear program in the proof of \cref{lem:member}.
In contrast, deciding whether a committee is in the core is coNP-complete~\citep{BrillGoPe24}, so the analogous problems for the core are not known to lie in these classes.
For hardness, we reduce from problems on Boolean circuits.
We may assume that every gate is an AND, OR, NOT, or identity gate with at most two inputs, and that every input and every gate is used by at most two gates; this can be achieved in polynomial time by adding identity gates, without changing the computed function.
Given such a circuit with inputs $1,\dots,\ell$ and output gate $g^*$, we introduce two variables $a_j$ and $a'_j$ for each input $j$ and one variable $z_g$ for each gate $g$, and we identify the sign $1$ with ``true''.
Only the variables $a_j$ are used as inputs of gates; the variables $a'_j$ serve as copies that make every input assignment locally optimal.
Consider the following \emph{constraints}: first, $a_j = a'_j$ for each input $j$; then, for each gate $g$ in topological order, the constraint that $z_g$ equals the function of $g$ applied to the variables of its inputs.
Number these constraints from $1$ to $A$ in this order, and let
\[
f(x) = -\sum_{h=1}^{A} 2^{A-h}\,[\,x \text{ violates constraint } h\,],
\]
where $[\cdot]$ denotes the indicator function.
Each constraint involves at most three variables, and each variable occurs in at most three constraints, so $f$ is a local objective.
The weights ensure that the local optima of $f$ are exactly the assignments that satisfy all constraints.

\begin{lemma}\label{lem:circuit}
An assignment is locally optimal for $f$ if and only if it satisfies all constraints.
In particular, the locally optimal assignments correspond one-to-one to the inputs of the circuit, and $z_{g^*}$ equals the output of the circuit on the corresponding input.
\end{lemma}

\begin{proof}
An assignment satisfying all constraints attains the maximum value $0$, so it is locally optimal.
Conversely, let $x$ violate some constraint, and let $h$ be the first violated one.
If constraint $h$ is $a_j = a'_j$, flipping $a'_j$ satisfies it and affects no other constraint.
If constraint $h$ belongs to a gate $g$, flipping $z_g$ satisfies it and affects only the constraints of the gates using $g$, which come later; their total weight is less than $2^{A-h}$.
In both cases, the flip increases $f$, so $x$ is not locally optimal.
\end{proof}

\begin{proof}[Proof of \cref{thm:select}]
Given a circuit, we construct $f$ as above, apply \cref{prop:encode} to it, and let $c$ be the positive candidate in the first slot of $z_{g^*}$.
By \cref{prop:encode}(i) and \cref{lem:circuit}, the committees with property $\mathcal{P}$ correspond one-to-one to the inputs of the circuit.
Moreover, each such committee $W$ contains the candidate of sign $x(W)_v$ in both slots of each variable $v$, so it contains $c$ if and only if the circuit outputs true on the corresponding input.
Hence some committee with property $\mathcal{P}$ contains $c$ if and only if the circuit is satisfiable, every such committee contains $c$ if and only if the circuit outputs true on every input, and the number of such committees containing $c$ equals the number of satisfying inputs.
These problems on circuits are NP-complete, coNP-complete, and \#P-complete under parsimonious reductions, respectively~\citep{AroraBa09,Valiant79}, which proves (a)--(c).

For (d), the number of committees with property $\mathcal{P}$ in the above construction is always $2^\ell$, so we modify the construction.
We add two variables $p$ and $p'$ and append two constraints at the end: the first requires that $p = p'$ if $z_{g^*}$ is true and that $p$ is false otherwise, and the second requires that $p = p'$ if $z_{g^*}$ is true and that $p'$ is false otherwise.
The resulting function is again a local objective.
We claim that an assignment is locally optimal if and only if it satisfies all constraints.
If the first violated constraint is one of the original constraints, the argument of \cref{lem:circuit} applies, since the two new constraints come later.
If the first new constraint is the first violated one, flipping $p$ satisfies it and can only violate the second new constraint, whose weight is smaller.
If the second new constraint is the first violated one, then $z_{g^*}$ is false, since otherwise the first new constraint would give $p = p'$; hence flipping $p'$ satisfies the second new constraint without affecting the first.
Consequently, every input on which the circuit outputs true yields two locally optimal assignments, and every other input yields one.
The number of committees with property $\mathcal{P}$ is therefore $2^\ell$ plus the number of satisfying inputs, which proves (d); in fact, a single call to an algorithm counting these committees suffices.
\end{proof}

\subsection{Predicting Local Search}\label{subsec:predict}

Next, we consider the committee returned by local search.
A \emph{run} of local search from a committee $W_0$ with respect to an objective is a sequence of committees starting at $W_0$, in which each committee is obtained from the previous one by a swap that increases the objective, and which ends at a committee that admits no such swap.
Our starting point is the following consequence of the work of \citet{MonienTs10} on local max-cut, as presented in the thesis of \citet{Tscheuschner12}.
Recall that a linear bounded automaton is a Turing machine whose head never leaves the part of the tape containing the input, and that deciding whether a given deterministic linear bounded automaton halts on a given input is PSPACE-complete (see, e.g., \citep{GareyJo79}).

\begin{lemma}[\citep{MonienTs10,Tscheuschner12}]\label{lem:mt}
Given a deterministic linear bounded automaton and an input, one can compute in polynomial time a graph of maximum degree four with positive integer edge weights, a cut $\hat{x}$, and a vertex $v^*$ such that every locally optimal cut that can be reached from $\hat{x}$ by a sequence of improving flips assigns the same sign to $v^*$, and this sign is $1$ if and only if the automaton halts on the input.
\end{lemma}

\begin{proof}
We use the proof of \citet[Theorem~3.7.1, pp.~85--91]{Tscheuschner12}.
There, the configurations of the automaton are encoded by bit vectors of a common length; we use a standard binary encoding from which the successor of a configuration can be computed in polynomial time, and in which one fixed entry of each vector indicates whether the state of the configuration is halting.
Using the Enforcing Theorem~\citep[Theorem~3.5.22]{Tscheuschner12}, one constructs in polynomial time a graph of maximum degree four with positive rational edge weights, which we scale to integers, a cut of this graph, and a set $V^+$ of vertices such that all locally optimal cuts that can be reached from this cut by sequences of improving flips agree on $V^+$.
At every such local optimum, the signs of designated vertices in $V^+$, one for each entry of the bit vectors, encode the configuration reached after more steps than there are configurations, where halting configurations are repeated forever; thus this configuration is halting if and only if the automaton halts.
Letting $v^*$ be the vertex carrying the entry that indicates whether the state is halting yields the lemma.
\end{proof}

We are now ready to show that predicting the outcome of local search is PSPACE-complete.

\begin{theorem}\label{thm:predict}
Let the objective be the PAV score, or $\HE_q$ for a rational quota $q$ with $\frac{n}{k+1}\le q\le\frac{n}{k}$.
Given an election, a committee $W_0$, and a candidate $c$, deciding whether some run of local search from $W_0$ ends at a committee containing $c$ is PSPACE-complete, and so is deciding whether every run does.
The same holds in each of the following variants:
\begin{enumerate}
\item[(a)] each run stops as soon as it reaches a committee satisfying BPI, or as soon as it reaches a committee in the Droop core+, and otherwise ends as before;
\item[(b)] only swaps that increase the objective by the largest possible amount are allowed, or the swap in each step is chosen by any fixed deterministic rule that, given the election and the current committee, selects an improving swap in polynomial time whenever one exists;
\item[(c)] instead of being given, $W_0$ is the committee returned by AV, sequential PAV, or reverse sequential PAV, and runs may break ties in these rules arbitrarily.
\end{enumerate}
\end{theorem}

\begin{proof}
For membership, note that the objective of every committee can be computed exactly in polynomial time (for $\HE_q$ by (B1), and by \cref{lem:opt} if $q = \frac{n}{k+1}$), and that each run visits at most $\binom{m}{k}$ committees because the objective increases in every step.
A nondeterministic algorithm can therefore follow a run while storing only the current committee, and accept if the run ends at a committee containing $c$; this shows that the first problem is in NPSPACE, and the same algorithm with the opposite answer shows that the complement of the second problem is in NPSPACE.
The variants are handled in the same way, since the stopping conditions in (a) can be checked in polynomial time, the swaps allowed in (b) can be determined in polynomial time, and the rules in (c) take polynomially many steps.
Since NPSPACE $=$ PSPACE~\citep{Savitch70} and PSPACE is closed under complement, all problems are in PSPACE.

For hardness, consider a deterministic linear bounded automaton with an input, and let $\hat{x}$ and $v^*$ be as in \cref{lem:mt}.
The cut weight of the graph in \cref{lem:mt} is a local objective, so we can apply \cref{prop:encode} to it; let $W_0$ be the consistent proper committee with assignment $\hat{x}$ and empty slot $o$, and let $c$ be the positive candidate in the first slot of $v^*$.
By \cref{prop:encode}(ii), along every run from $W_0$, all committees are consistent proper committees, and their assignments form a sequence of improving flips starting from $\hat{x}$, possibly with repetitions.
The final committee $W$ of a run is locally optimal, so by \cref{prop:encode}(i), its assignment $x(W)$ is a locally optimal cut that can be reached from $\hat{x}$ by improving flips, and $W$ contains $c$ if and only if $x(W)_{v^*} = 1$.
By \cref{lem:mt}, this holds for every run if the automaton halts and for no run otherwise.
Hence both problems are PSPACE-hard, and so are their versions in (b), since every allowed run is a run.
For $\HE_q$, the runs are the same by \cref{prop:encode}(iii).

For (a), recall from \cref{prop:encode}(i) that in our election, the committees satisfying BPI and the committees in the Droop core+ are exactly the locally optimal committees; hence the first such committee of a run is its final committee.
For (c), we use \cref{lem:favor}.
For AV and sequential PAV, we apply \cref{lem:favor} with $\hat{x}$, so that these rules return consistent proper committees with assignment $\hat{x}$.
For reverse sequential PAV, we apply \cref{lem:favor} with $-\hat{x}$ in place of $\hat{x}$, so that this rule returns a consistent proper committee whose assignment is $\hat{x}$ or $\hat{x}^v$ for some $v$ with $\Delta_v(\hat{x})>0$.
In the latter case, every sequence of improving flips from $\hat{x}^v$ can be extended to one from $\hat{x}$ by flipping $v$ first, so every locally optimal cut reachable from $\hat{x}^v$ is also reachable from $\hat{x}$.
The argument above then applies to all three rules.
\end{proof}

\section{Party-Approval Elections}\label{sec:party}

In a \emph{party-approval election}, the candidates are partitioned into \emph{parties}, each consisting of at least $k$ candidates that are approved by exactly the same voters~\citep{BrillGoPe24,BeckerGrPe26}; we call two candidates of the same party \emph{copies} of each other.
Such elections model the apportionment of seats to parties based on approval ballots.
\citet{BrillGoPe24} showed that PAV committees are in the core of party-approval elections; their argument shows that, in such elections, every committee satisfying BPI at the Hare quota is in the core~\citep{GolzYa26,Casey26}.
\citet{GolzYa26} strengthened this by showing that, at the Hare quota, BPI is even equivalent to frugal Lindahl priceability in such elections, and the latter is equivalent to core+~\citep{BeckerGrPe26}.
The following lemma is the analogue of this equivalence at the Droop quota; it also follows from the argument of \citet[Proposition~6.8]{BeckerGrPe26}, who observed that their harmonic entropy rule coincides with PAV on party-approval elections.

\begin{lemma}\label{lem:partyBPI}
In a party-approval election, a committee is in the Droop core+ if and only if it satisfies BPI.
\end{lemma}

\begin{proof}
Every committee in the Droop core+ satisfies BPI by \cref{lem:bpi}.
Conversely, let $W$ satisfy BPI.
By \cref{lem:bpi}, it suffices to show that $R_c(W)\le n/(k+1)$ for every $c\in W$.
If some copy $c'$ of $c$ is not in $W$, then $R_c(W) = R_{c'}(W)\le n/(k+1)$.
Otherwise, $W$ contains the whole party of $c$, which has at least $k$ candidates, so $W$ consists of copies of $c$, and every voter approving $c$ has utility $k$; hence $R_c(W)\le n/(k+1)$.
\end{proof}

Despite this equivalence, and in contrast to the polynomial-time algorithm of \citet{BrillGoPe24} for the core at the Hare quota, finding a committee in the Droop core+ of a party-approval election remains hard.

\begin{theorem}\label{thm:party}
In party-approval elections, finding a committee in the Droop core+ (equivalently, a committee satisfying BPI) and finding a locally optimal committee are PLS-complete.
Moreover, there are party-approval elections with $O(k)$ parties and a committee $W_0$ such that every sequence of swaps from $W_0$ that increases the PAV score in each step and ends at a committee satisfying BPI consists of $2^{\Omega(k)}$ swaps.
\end{theorem}

\begin{proof}
Membership in PLS follows from \cref{lem:member}.
For hardness and the lower bound, we modify the construction in the proof of \cref{prop:encode}: after constructing the voters of \cref{lem:realize}, we replace every candidate by $k+1$ copies, where each voter approves either all or none of the copies, and then add the voters of \cref{lem:pairs}, each approving all copies of the candidates in two slots.
The resulting election is a party-approval election with at most $2k$ parties and at most $2k(k+1)$ candidates.
Here, the slot of a copy is the slot of the original candidate, and a committee is proper if it contains at most one candidate from each slot.

The PAV score of a committee depends only on how many copies of each original candidate it contains, so the voters of \cref{lem:realize} still assign the prescribed scores to proper committees.
We claim that \cref{lem:pairs} remains valid.
Its proof uses the sizes of the slots only in part~(b), through the fact that every slot contains at most two members.
Now let $W$ be a committee that is not proper, so that some slot contains at least two members.
Then the number $\ell$ of empty slots is at least two, and the $k+1-\ell$ occupied slots contain $k$ members, i.e., $\ell-1$ members in excess of one per occupied slot.
Since $1/(1+a)\ge\frac12 - \frac{a-1}{6}$ for every integer $a\ge 1$, the added voters contribute at least
\[
\gamma\Bigl((\ell-1) + \frac{k+1-\ell}{2} - \frac{\ell-1}{6}\Bigr) = \gamma\Bigl(\frac{k}{2}+\frac{\ell-1}{3}\Bigr)
\]
to $R_c(W)$ for every candidate $c$ in an empty slot, so the remainder of the proof of part~(b) applies.
Parts~(a), (c), and~(d) hold with the same proofs, where in~(d), a swap that replaces a member by another candidate of the same slot yields a proper committee.
Consequently, \cref{lem:criterion} remains valid, and so do statements (i)--(iii) of \cref{prop:encode} and their proofs, except that each locally optimal assignment now corresponds to several committees in~(i); note that a swap between two copies of the same candidate does not change the PAV score.
The proofs of \cref{thm:pls,thm:long} therefore apply verbatim.
\end{proof}

\begin{remark}\label{rem:party}
In the same way, \cref{thm:select} extends to party-approval elections if ``contains $c$'' is replaced by ``contains a copy of $c$'', i.e., if one asks whether the party of $c$ receives a seat.
In the counting problems, each committee in the proof of \cref{thm:select} corresponds to $(k+1)^k$ committees, one for each choice of a copy in every occupied slot.
Hence both counting problems remain \#P-complete under polynomial-time Turing reductions, and if one counts the distinct allocations of seats to parties instead of the committees, the reduction for~(c) is again parsimonious.
Similarly, \cref{thm:predict} for a given committee $W_0$, together with its variants~(a) and~(b), extends to party-approval elections.
We do not know whether variant~(c) extends as well; for instance, AV may select $k$ copies of the same candidate, which yields a committee that is not proper.
\end{remark}

\section{Prescribing PAV Scores: Proof of \texorpdfstring{\cref{lem:realize}}{Lemma 3.3}}\label{sec:realize}

The proof consists of four steps.
We first write $g$ as a combination of products of signs (Step~1), then construct ballots whose total score is a single such product at proper committees with a given empty slot and zero at all other proper committees (Step~2), combine these ballots using small multiplicities (Step~3), and finally make all multiplicities nonnegative (Step~4).

Throughout the proof, we pretend that each single slot contains a second, negative candidate; at the end, we delete these extra candidates.
They belong to no proper committee of the actual election, so this does not affect the PAV scores that we prescribe, and we may treat all slots as binary.
We number the slots $0,1,\dots,k$ and identify each full set with the vector $x\in\{-1,1\}^{k+1}$ of the signs of its candidates, writing $T_x$ for the full set with sign vector $x$; we only need to consider vectors with $x_i = 1$ for every single slot $i$.
For a set $S$ of slots, let $\chi_S(x) = \prod_{i\in S}x_i$, with $\chi_\emptyset = 1$.
Until the last step, we allow ballots with negative integer multiplicities, and the \emph{score} of a collection of ballots at a proper committee is its PAV score, counted with multiplicities.

\emph{Step 1: Products of signs.}
A function $\psi$ of the signs in a set $S_0$ of at most $r$ slots can be written as $\psi(x) = \sum_{S\subseteq S_0}c_S\,\chi_S(x)$, where $c_S$ is the average of $\psi(x)\chi_S(x)$ over the $2^{|S_0|}$ sign vectors on $S_0$ (this is the Fourier expansion of $\psi$; see, e.g., \citep{ODonnell14}); thus, if $\psi$ is integer-valued, then $2^r c_S$ is an integer.
Applying this to the given tables, we obtain for each slot $j$ integers $a_{j,S}$ with $2^r\, g(T_x - j) = \sum_{S} a_{j,S}\,\chi_S(x)$, where $S$ ranges over polynomially many sets of at most $r$ binary slots other than $j$.
Since the functions $\chi_S$ are orthogonal, $a_{j,S}/2^r$ is the average of $g(T_x-j)\,\chi_S(x)$ over all sign vectors $x$ on the binary slots other than $j$, so $|a_{j,S}|\le 2^r M$.
Let $P = \operatorname{lcm}(1,\dots,k+1-r)$.
Since $\operatorname{lcm}(1,\dots,t)\ge 2^{t-1}$ for every positive integer $t$ (by \citet{Nair82} for $t\ge 7$, and directly for $t\le 6$), the assumption $k > 2r+\log_2 M$ gives $P\ge 2^{k-r} > 2^r M\ge |a_{j,S}|$.

\emph{Step 2: One product at one empty slot.}
We show that for every slot $j$, every set $S$ of at most $r$ slots not containing $j$, and every integer $p$ with $2\le p\le k+1-r$, a polynomial-size collection of ballots has score $\frac{(k+1)\,r!}{p}\,\chi_S(x)$ at $T_x - j$ and score $0$ at $T_x-h$ for $h\ne j$, up to an additive constant that depends neither on $x$ nor on the empty slot.

If $S = \emptyset$, consider for each slot $h\ne j$ a set $D'$ of $p-1$ slots other than $h$ and $j$, and take $r!$ ballots approving all candidates in $D'\cup\{h\}$ and $-r!$ ballots approving all candidates in $D'\cup\{j\}$.
A ballot approving all candidates in a set $D$ of $p$ slots has score $H_p - 1/p$ at proper committees whose empty slot is in $D$ and $H_p$ otherwise.
Hence, at a proper committee with empty slot $h_0$, these ballots have score $\frac{r!}{p}\sum_{h\ne j}\bigl([h_0 = j] - [h_0 = h]\bigr) = \frac{(k+1)\,r!}{p}[h_0 = j] - \frac{r!}{p}$, where $[\cdot]$ denotes the indicator function.

If $S\ne\emptyset$, let $s = |S|$ and $d = p-1$.
For a set $D$ of $d$ slots disjoint from $S$, the \emph{group} $B_D$ consists of $2^s$ ballots, one for each $\sigma\in\{-1,1\}^S$; the ballot for $\sigma$ approves the candidate of sign $\sigma_i$ in each slot $i\in S$ and all candidates in $D$, and it has multiplicity $\prod_{i\in S}\sigma_i$.
At $T_x - h$, the score of $B_D$ is $0$ if $h\in S$, since ballots that differ only in slot $h$ cancel.
If $h\notin S$, the ballots that agree with $x$ in exactly $a$ slots of $S$ have multiplicity $(-1)^{s-a}\chi_S(x)$ and approve $a + |D\setminus\{h\}|$ members of $T_x-h$, so the score of $B_D$ is $\chi_S(x)$ times
\[
\alpha_{d'} = \sum_{a=0}^{s}(-1)^{s-a}\binom{s}{a}H_{d'+a} = \frac{(-1)^{s-1}(s-1)!}{(d'+1)(d'+2)\cdots(d'+s)},
\]
where $d' = d-1$ if $h\in D$ and $d' = d$ otherwise.
The sum is the $s$-th forward difference of the sequence $(H_{d'})$; the closed form holds for $s=1$ because $H_{d'+1} - H_{d'} = 1/(d'+1)$, and follows for larger $s$ by induction.
In particular, $\alpha_{d-1} = (1 + s/d)\,\alpha_d$, so the score of $B_D$ is multiplied by $1+s/d$ when $D$ contains the empty slot.
For example, if $S = \{i\}$, then $B_D$ consists of a ballot with multiplicity $1$ that approves the positive candidate of slot $i$ and all candidates in $D$, and a ballot with multiplicity $-1$ that approves the negative candidate of slot $i$ and all candidates in $D$.
At $T_x-h$ with $h\notin D\cup\{i\}$, these ballots approve $d+1$ and $d$ members, respectively, if $x_i = 1$, and $d$ and $d+1$ members otherwise, so their score is $x_i(H_{d+1}-H_d) = x_i/(d+1)$; similarly, their score is $x_i/d$ if $h\in D$ and $0$ if $h = i$.

To produce a nonzero score only at $T_x-j$, we combine groups with integer weights $\omega_D$ on $d$-sets $D$ disjoint from $S$; we call $\sum_{D\ni h}\omega_D$ the \emph{total weight} of a slot $h$.
We choose the weights so that $\sum_D\omega_D = s$ and every slot $h\notin S\cup\{j\}$ has total weight $-d$.
Since each set $D$ contains $d$ slots, the total weights of all slots sum to $ds$; as the slots in $S$ have total weight $0$ and the $k-s$ slots outside $S\cup\{j\}$ have total weight $-d$, the total weight of $j$ is $ds + d(k-s) = dk$.
Hence, for $h\notin S$, the weighted sum of the groups has score $\alpha_d\,\chi_S(x)\bigl(\sum_D\omega_D + \frac{s}{d}\sum_{D\ni h}\omega_D\bigr)$ at $T_x-h$, which is $0$ if $h\ne j$ and $(k+1)s\,\alpha_d\,\chi_S(x)$ if $h = j$; for $h\in S$, its score is $0$ as shown above.
Such weights can be found as follows: start with weight $s$ on an arbitrary $d$-set disjoint from $S$, and while some slot $h\notin S\cup\{j\}$ has total weight greater than $-d$, choose a set $D'$ of $d-1$ slots disjoint from $S\cup\{h,j\}$, which exists because $k+1\ge r+p\ge s+d+1$, and add $1$ to the weight of $D'\cup\{j\}$ and $-1$ to that of $D'\cup\{h\}$.
Each update decreases the total weight of $h$ by one, increases that of $j$ by one, and leaves all other totals unchanged; since the total weight of each slot starts at $0$ or $s$, the procedure stops after at most $k(s+d)\le k^2$ updates.
Finally, multiplying all multiplicities by the integer $(-1)^{s-1}\frac{r!}{s!}(p+1)(p+2)\cdots(p+s-1)$ turns the score at $T_x-j$ into $\frac{(k+1)\,r!}{p}\chi_S(x)$.

\emph{Step 3: Combining denominators.}
For each prime at most $k+1-r$, take its largest power that does not exceed $k+1-r$, and let $p_1,\dots,p_\ell$ be these prime powers.
They are pairwise coprime, lie between $2$ and $k+1-r$, and their product is $P$.
For an integer $a$ with $|a|<P$, choose integers $0\le \zeta_t<p_t$ with $\zeta_t P/p_t\equiv a \pmod{p_t}$, which is possible because $P/p_t$ and $p_t$ are coprime.
Then $\sum_t\zeta_tP/p_t\equiv a$ modulo every $p_t$ and hence modulo $P$, so $\sum_t \zeta_t/p_t - a/P$ is an integer of absolute value at most $\ell$; subtracting this integer times $p_1$ from $\zeta_1$, we obtain integers with $a/P = \sum_t\zeta_t/p_t$ and $|\zeta_t|\le(\ell+1)k$.

Fix a slot $j$.
Applying this to each $a = a_{j,S}$ and taking $\zeta_t$ copies of the collection of Step~2 for $j$, $S$, and $p_t$ (with negated multiplicities if $\zeta_t<0$), we obtain a collection whose score is $\sum_S\frac{(k+1)\,r!}{P}\,a_{j,S}\,\chi_S(x) = \lambda\, g(T_x-j)$ at $T_x - j$ and $0$ at $T_x-h$ for $h\ne j$, up to an additive constant, where $\lambda = (k+1)\,r!\,2^r/P$.
Taking these collections together for all slots $j$, we obtain ballots whose score at every proper committee $W$ is $\lambda\,g(W)$, up to an additive constant that does not depend on $W$.
We remark that using the denominator $P$ directly would require exponentially many voters; the small numerators $\zeta_t$ avoid this.

\emph{Step 4: Removing negative multiplicities.}
Every ballot constructed so far approves the candidate of sign $\sigma_i$ in each slot $i$ of some set $S$, for some $\sigma\in\{-1,1\}^S$, together with all candidates in a nonempty set $D$ of slots disjoint from $S$.
For $t\in\{0,\dots,k\}$, let $S+t$ and $D+t$ be obtained by adding $t$ to every slot modulo $k+1$.
The \emph{rotation class} of the ballot consists of, for each $t$ and each sign vector on $S+t$, the ballot defined by $S+t$, this sign vector, and $D+t$.
Its score is the same at all proper committees.
Indeed, for fixed $t$, the total score of the ballots over all sign vectors on $S+t$ does not depend on the signs of the committee, and it depends on the empty slot $h$ only through whether $h$ belongs to $S+t$, to $D+t$, or to neither; as $t$ varies, $h$ belongs to $S+t$ for exactly $|S|$ values of $t$ and to $D+t$ for exactly $|D|$ values.
For every ballot with negative multiplicity $-w$, we add $w$ copies of its rotation class.
Since the class contains the ballot itself, all multiplicities become nonnegative, while the scores of all proper committees change by the same amount.

Finally, we delete the extra candidates of the single slots.
Every ballot still approves all candidates of the slots in its nonempty set $D$, as required.

It remains to bound the number of voters.
By Step~1, the number of pairs $(j,S)$ with $a_{j,S}\ne 0$ is at most $2^r$ times the number of given functions.
For each such pair and each $p_t$, the multiplicities in the collection of Step~2 have absolute values summing to $2k\cdot r!$ if $S=\emptyset$.
If $S\ne\emptyset$, the weights satisfy $\sum_D|\omega_D|\le r+2k^2$, each group consists of $2^s\le 2^r$ ballots, and the final factor is at most $r!\,k^{r-1}$ because $p+s-1\le k$; hence, the absolute values sum to $O(k^{r+1})$ for fixed $r$.
Step~3 uses $\ell\le k$ prime powers with $|\zeta_t|\le (\ell+1)k\le (k+1)^2$, and in Step~4, each rotation class consists of at most $(k+1)2^r$ ballots.
Therefore, each pair $(j,S)$ accounts for $O(k^{r+5})$ voters, and the number of voters is polynomial in $k$ and the size of the tables.
In particular, apart from the requirement $k>2r+\log_2 M$, this number does not depend on $M$: the possibly exponentially large values of $g$ affect only the scaling factor $\lambda$.
\qed

\section{Short Ballots and Small Committees}\label{sec:short}

We now turn to the positive side.
Let $d$ denote the largest number of candidates approved by a single voter.
Finding a committee that satisfies BPI or is locally optimal becomes easy when ballots are short.
Indeed, every voter approves at most $\min\{d,k\}$ members of a committee $W$, so $\PAV(W)\le nH_{\min\{d,k\}}$, and $\operatorname{lcm}(1,\dots,\min\{d,k\})\cdot\PAV(W)$ is an integer.
Hence, whichever improving swaps it performs, local search PAV reaches a locally optimal committee, which satisfies BPI by \cref{lem:localbpi}, after at most $nH_{\min\{d,k\}}\operatorname{lcm}(1,\dots,\min\{d,k\})$ swaps; for instance, this bound is $3n$ if every voter approves at most two candidates.
By the prime number theorem, $\operatorname{lcm}(1,\dots,t) = e^{(1+o(1))t}$, so this bound is $n\cdot 2^{O(\min\{d,k\})}$, and both problems can be solved in polynomial time when $\min\{d,k\} = O(\log(n+m))$.
The exponential dependence cannot be avoided: the lower bound of $2^{\Omega(k)}$ swaps in \cref{thm:long} is also a lower bound of $2^{\Omega(\min\{d,k\})}$ swaps.
Moreover, if $\min\{d,k\} = O(\log(n+m))$, every run of local search PAV consists of polynomially many swaps, so it can be guessed and checked in polynomial time.
Then, for the PAV score, deciding whether some run in \cref{thm:predict} ends at a committee containing $c$ is in NP, deciding whether every run does is in coNP, and if the swaps are chosen by a deterministic rule as in \cref{thm:predict}(b), the final committee can be computed in polynomial time.
In \cref{sec:short-hard}, we show that for a given starting committee, the first two problems are NP-hard and coNP-hard, respectively, even when every voter approves at most two candidates.

For the Droop core+, local search PAV does not suffice, since BPI is a weaker requirement in general.
For example, \citet[Figure~2]{BeckerGrPe26} considered an election with four voters and $k = 8$, in which voter~1 approves $\{c_1,c_2,c_3\}$, voter~2 approves $\{c_1,c_2,c_4\}$, and voters~3 and~4 approve $\{c_5,\dots,c_{10}\}$.
The committee $W = \{c_1,c_2,c_5,\dots,c_{10}\}$ maximizes the PAV score, so it is locally optimal and satisfies BPI.
However, voters~1 and~2 can deviate to $\{c_1,c_2,c_3,c_4\}$, which increases both of their utilities and is affordable at the Droop quota since $2 > 4\cdot\frac{4}{9}$; hence $W$ is not even in the ordinary Droop core.
In this section, we show that local search with respect to harmonic entropy at the exact Droop quota does not have this issue: once it can no longer make noticeable progress, the Droop core+ coincides with BPI.
As a consequence, the bound above for BPI extends to the Droop core+.
Throughout this section, we write $K = k+1$ and $Q = n/K$ for the Droop quota, and for a committee $W$, we call the members of $W$ \emph{winners} and the other candidates \emph{losers}.

\subsection{Harmonic Entropy at the Droop Quota}\label{subsec:entropy}

We first recall the harmonic entropy function of \citet{BeckerGrPe26}.
For a probability vector $x$ and an integer $\ell\ge 0$, the \emph{water level} $t_\ell(x)$ can be written in two ways~\citep[Lemma~5.1]{BeckerGrPe26}:
\begin{equation}\label{eq:levels}
t_\ell(x) = \max_{S}\frac{\sum_{a\in S}x_a}{|S|+\ell} = \min\Bigl\{t\ge 0:\ \sum_{a}(x_a - t)^+\le \ell t\Bigr\},
\end{equation}
where $S$ ranges over all nonempty sets of entries.
In particular, $t_0(x)$ is the largest entry of $x$.
The \emph{harmonic entropy} of $x$ is $F(x) = \sum_{\ell\ge0}\bigl(\frac{1}{\ell+1} - t_\ell(x)\bigr)$.
The \emph{Robin Hood operator} $\Phi$ maps $x$ to the vector obtained by replacing every entry $x_a$ by $\min\{x_a,t_1(x)\}$ and appending a new entry $t_1(x)$.
We use the following facts.
\begin{enumerate}
\item[(H1)] $F$ is continuous, concave, and symmetric, it does not change when entries equal to zero are added or removed, and it equals $H_{s-1}$ at the uniform distribution with $s$ entries~\citep[Proposition~5.2]{BeckerGrPe26}.
\item[(H2)] If $x$ has at most $K$ entries, then $\frac{1}{K+\ell}\le t_\ell(x)\le\frac{1}{\ell+1}$ and $t_\ell(x) - t_{\ell+1}(x)\ge\frac{1}{(K+\ell)(K+\ell+1)}$. Indeed, the bounds follow by considering the set of all entries and by noting that every ratio in~\eqref{eq:levels} is at most $\frac{1}{\ell+1}$, and if $S$ attains $t_{\ell+1}(x)$, then $t_\ell(x)\ge\frac{|S|+\ell+1}{|S|+\ell}\,t_{\ell+1}(x)$. Moreover, if every entry changes by at most $v$, then every ratio in~\eqref{eq:levels}, and hence $t_\ell$, changes by at most $v$.
\item[(H3)] For $\ell\ge 1$, we have $\sum_a(x_a - t_\ell(x))^+ = \ell\, t_\ell(x)$, and every set attaining the maximum in~\eqref{eq:levels} contains every entry larger than $t_\ell(x)$ and no entry smaller than $t_\ell(x)$, since adding the former or removing the latter would increase the ratio.
\item[(H4)] Moving an amount from an entry to a smaller entry, without making the former smaller than the latter, does not increase any water level~\citep[Lemma~E.2]{BeckerGrPe26}. In particular, this holds if several largest entries are lowered together in order to raise a smaller entry.
\item[(H5)] Let $\ell\ge 1$, and let $x'$ be obtained from $x$ by changing some entries without changing their sum. If all of these entries exceed $t_\ell(x)$ both in $x$ and in $x'$, then $t_\ell(x') = t_\ell(x)$. Indeed, the sums in the second formula of~\eqref{eq:levels} agree for $x$ and $x'$ for every $t\le t_\ell(x)$.
\item[(H6)] $t_\ell(\Phi(x)) = t_{\ell+1}(x)$ for every $\ell\ge 0$, and $F(\Phi(x)) = F(x) + t_0(x)$~\citep[Section~5 and Lemma~B.1]{BeckerGrPe26}.
\end{enumerate}

The results of Becker et al.\ in \cref{sec:prelim} concern quotas above the Droop quota.
The following lemma provides what we need at the Droop quota itself.

\begin{lemma}\label{lem:opt}
Let $W$ be a committee.
Every optimal payment system for $W$ at quota $Q$ satisfies $p_{ic}\ge 1/(8K^2)$ for every voter $i$ and every $c\in A_i\cap W$, and $p_{ic} = r_i$ for every $c\in W$ with $P_c<Q$ and every $i\in N_c$.
Moreover, $\HE_Q(W)$ and an optimal payment system for $W$ at quota $Q$ can be computed in polynomial time.
\end{lemma}

\begin{proof}
An optimal payment system exists, because the payment systems for $W$ with total payments at most $Q$ form a nonempty compact set (every voter may keep her entire unit as reserve) and $F$ is continuous.
Let $(r,p)$ be optimal, and write $x_i$ for the distribution of voter $i$.
Each reserve satisfies $r_i\ge 1/K$, since it is a largest of at most $K$ entries summing to one.

Suppose that $P_c<Q$ and $p_{ic}<r_i$ for some $c$ and $i\in N_c$.
Then voter $i$ can raise $p_{ic}$ by a sufficiently small amount and lower all of her largest entries, which include her reserve, equally by the same amount in total.
This keeps a payment system with total payments at most $Q$, decreases $t_0(x_i)$, and by (H4) increases no other water level, so it increases the harmonic entropy, contradicting optimality.

Suppose next that $p_{ic} < 1/(8K^2)$ for some $i$ and $c$.
Then $p_{ic}<r_i$, so $P_c = Q = n/K$ by the previous paragraph; since $|N_c|\le n$, some voter $j\in N_c$ pays at least $1/K$ to $c$, and $j\ne i$ because $p_{ic}<1/K$.
Let $j$ lower her payment to $c$ by a small amount and add it to her reserve, and let $i$ raise her payment to $c$ by the same amount, lowering her largest entries together; this keeps $P_c$ unchanged.
For voter $j$, every ratio in~\eqref{eq:levels} increases by at most the amount divided by $\ell+1$; moreover, for $\ell\ge K$, both changed entries exceed $\frac{1}{\ell+1}\ge t_\ell(x_j)$, so by (H5), these levels do not change.
Hence the harmonic entropy of $j$ decreases by at most the amount times $H_K$.
For voter $i$ and $1\le\ell\le 5K^2$, (H2) gives $t_\ell(x_i)\ge\frac{1}{K+\ell}>\frac{1}{8K^2}>p_{ic}$, while her largest entries exceed $t_\ell(x_i)$.
By (H3), for a sufficiently small amount, every set attaining $t_\ell(x_i)$ contains the lowered entries but not the entry for $c$, so $t_\ell(x_i)$ decreases by at least the amount divided by $K+\ell$; by (H4), no level of $x_i$ increases.
Hence the harmonic entropy of $i$ increases by at least the amount times $H_{K+5K^2} - H_K \ge \ln\frac{5K^2+K+1}{K+1} > \ln(eK)\ge H_K$, where the strict inequality holds because $5K^2+K+1>eK(K+1)$.
The total harmonic entropy therefore increases, contradicting optimality.

Since every optimal payment system satisfies $p_{ic}\ge 1/(8K^2)$, we may impose these bounds without changing the optimum.
Then for $\ell\ge 8K^2$, every entry of $x_i$ exceeds $\frac{1}{\ell+1}\ge t_\ell(x_i)$, so by (H3), the set of all entries attains $t_\ell(x_i)$, which therefore equals $1/(u_i(W)+1+\ell)$ and does not depend on the payment system.
For $\ell<8K^2$, we represent $t_\ell(x_i)$ by a variable $t_{i\ell}$ together with the constraints $t_{i\ell}\ge x_{ia}$ for all entries $a$ if $\ell = 0$, and with variables $e_{i\ell a}\ge 0$ satisfying $e_{i\ell a}\ge x_{ia} - t_{i\ell}$ and $\sum_ae_{i\ell a}\le\ell t_{i\ell}$ if $\ell\ge 1$.
By~\eqref{eq:levels}, maximizing $\sum_i\sum_{\ell<8K^2}(\frac{1}{\ell+1}-t_{i\ell})$ over these variables and all payment systems with total payments at most $Q$ yields an optimal payment system, and $\HE_Q(W)$ is the optimal value plus $\sum_i\sum_{\ell\ge 8K^2}\bigl(\frac{1}{\ell+1} - \frac{1}{u_i(W)+1+\ell}\bigr) = \sum_i\bigl(H_{8K^2+u_i(W)} - H_{8K^2}\bigr)$.
This linear program has $O(nK^3)$ variables and constraints.
\end{proof}

\subsection{Main Results}\label{subsec:main-short}

Our main structural result shows that once local search with respect to $\HE_Q$ can no longer make noticeable progress, the Droop core+ reduces to BPI.

\begin{theorem}\label{thm:collapse}
Let $\theta = 1/(10^{11}nK^9)$, and let $W$ be a committee such that no swap increases $\HE_Q(W)$ by more than $\delta$, where $0\le\delta<\theta$.
Then the following statements hold.
\begin{enumerate}
\item[(a)] $R_h(W)\le Q+\delta$ for every $h\in C\setminus W$.
\item[(b)] $W$ admits a payment system in which every total payment and every reserve total is at most $\max\{Q-\theta,\ \max_{h\in C\setminus W}R_h(W)\}$.
\end{enumerate}
In particular, $W$ is in the Droop core+ if and only if it satisfies BPI.
\end{theorem}

The last statement follows from (b) and \cref{lem:bpi}.
\Cref{thm:collapse} stands in contrast to the example of Becker et al.\ above, where a committee satisfies BPI but is not in the Droop core+.
Thus, once harmonic entropy can no longer be improved noticeably, a violation of the Droop core+ can only come from a single candidate.
Applying \cref{thm:collapse} with $\delta = 0$, we obtain the following consequence.

\begin{corollary}\label{cor:localopt}
Every committee that cannot be improved by a single swap with respect to $\HE_Q$ is in the Droop core+.
In particular, every committee that maximizes $\HE_Q$ is in the Droop core+.
\end{corollary}

\Cref{cor:localopt} gives a direct proof of the existence of a committee in the Droop core+, which \citet{BeckerGrPe26} obtained by a limit argument over quotas above the Droop quota.
In fact, this proof only needs \cref{lem:reserve} below with $\delta = 0$: if no swap increases $\HE_Q(W)$, then every optimal payment system for $W$ has $R_h\le Q$ for every $h\in C\setminus W$, in addition to $P_c\le Q$ for every $c\in W$, so $W$ is in the Droop core+ by \cref{lem:bpi}.
For computation, we use \cref{thm:collapse} as follows.

\begin{algorithm}[ht]
\caption{Local search for harmonic entropy at the Droop quota}\label{alg:short}
\begin{algorithmic}[1]
\State $W\gets$ an arbitrary committee
\While{$W$ is not in the Droop core+}
\State replace $W$ by a committee $W'$ that maximizes $\HE_Q(W')$ among all committees obtained from $W$ by a swap
\EndWhile
\State \Return $W$
\end{algorithmic}
\end{algorithm}

\begin{theorem}\label{thm:short}
Let $d$ be the largest number of candidates approved by a voter.
\Cref{alg:short} returns a committee in the Droop core+ after at most $nk\max\{10^{11}nK^9,\ K\operatorname{lcm}(1,\dots,\min\{d,K\})\}$ swaps, and it runs in time $\operatorname{lcm}(1,\dots,\min\{d,K\})\cdot\mathrm{poly}(n,m)$.
In particular, a committee in the Droop core+ can be computed in time $2^{O(\min\{d,k\})}\cdot\mathrm{poly}(n,m)$, and in polynomial time if $\min\{d,k\} = O(\log(n+m))$.
\end{theorem}

\begin{proof}
The condition of the while loop can be checked by the linear program in the proof of \cref{lem:member}, and $\HE_Q$ can be computed in polynomial time by \cref{lem:opt}, so each iteration takes polynomial time.
Consider an iteration with committee $W$, and let $\delta$ be the largest increase of $\HE_Q(W)$ by a swap, or $\delta = 0$ if no swap increases $\HE_Q(W)$.
If $\delta\ge\theta$, the iteration increases $\HE_Q$ by at least $\theta$.
Otherwise, since $W$ is not in the Droop core+, it admits no payment system with all totals at most $Q$ by \cref{lem:bpi}, so \cref{thm:collapse}(b) yields a loser $h$ with $R_h(W)>Q$, and \cref{thm:collapse}(a) gives $\delta\ge R_h(W) - Q$.
Every voter $i\in N_h$ approves $h\notin W$ and at most $k$ members of $W$, so $u_i(W)+1\le\min\{d,K\}$; hence $R_h(W)$ is an integer multiple of $1/\operatorname{lcm}(1,\dots,\min\{d,K\})$, whereas $Q = n/K$ is a multiple of $1/K$.
It follows that the iteration increases $\HE_Q$ by at least $\min\{\theta,\ 1/(K\operatorname{lcm}(1,\dots,\min\{d,K\}))\}$.
Since $0\le\HE_Q\le\PAV\le nk$, this proves the bound on the number of swaps and on the running time.
The last statement holds because $\operatorname{lcm}(1,\dots,t) = e^{(1+o(1))t}$ by the prime number theorem.
\end{proof}

\Cref{thm:short} cannot be improved substantially for \cref{alg:short}: by \cref{thm:long,thm:starts} with $q = Q$, the algorithm may need $2^{\Omega(k)}$ swaps when it starts from the committee $W_0$ in \cref{thm:long} or from the outcome of AV, sequential PAV, or reverse sequential PAV, and since $d\le 2k$ in those elections, this is $2^{\Omega(\min\{d,k\})}$.
\Cref{thm:short} also shows that, unless every problem in PLS can be solved in polynomial time, our PLS-hardness results necessarily rely on ballots and committees whose sizes grow faster than logarithmically in the size of the election.
Interestingly, even with arbitrarily long ballots, computing a committee in the Droop core+ is fixed-parameter tractable with respect to the committee size, whereas exhaustive search over all committees takes time $m^{\Theta(k)}$.
This stands in contrast to computing a PAV committee, which is W[1]-hard with respect to the committee size and NP-hard even when every voter approves at most two candidates~\citep{AzizGaGu15}, and to deciding whether a given candidate belongs to some committee in the Droop core+, which is W[1]-hard with respect to the committee size even for such ballots (\cref{thm:select2}).

We now outline the proof of \cref{thm:collapse}.
\citet{BeckerGrPe26} showed that a loser whose reserve total reaches the quota can be brought into the committee: the voters who do not approve this loser spend their reserves on the winners that they approve, after which some winner has a total payment below the quota and can be replaced by the loser.
At the Droop quota, this argument only shows that no reserve total exceeds $Q$ by more than $\delta$ (\cref{lem:reserve}), so the difficulty lies with the losers whose reserve totals are close to $Q$.
We show that the winner who leaves the committee can be chosen freely among the winners with a total payment well below $Q$ that are approved by a given voter (\cref{lem:choice}).
Consider a loser $h$ whose reserve total is close to $Q$ and a winner $w$ whose total payment is well below $Q$.
Using this flexibility, we show that no winner whose total payment is close to $Q$ has two approvers such that one approves $w$ but not $h$, while the other approves $h$ but not $w$; otherwise, a transfer of payment between these two voters would increase harmonic entropy after replacing $w$ by $h$ by more than it can decrease harmonic entropy before the swap (\cref{lem:cross}).
As a consequence, every winner whose total payment is close to $Q$ either has an approver who approves no loser with a reserve total close to $Q$, or all of its approvers approve a common such loser; in the latter case, lowering the reserve total of this loser to the bound in \cref{thm:collapse}(b) also lowers the total payment to the winner.
We develop the tools for bringing in a loser in \cref{subsec:swap} (\cref{lem:swap,lem:reserve,lem:spend,lem:choice}), prove \cref{lem:cross} in \cref{subsec:cross}, and combine these results in \cref{subsec:collapse-proof}.

\subsection{Bringing in a Loser}\label{subsec:swap}

For the remainder of this section, we fix a committee $W$ and a number $\delta$ with $0\le\delta<\theta$ such that no swap increases $\HE_Q(W)$ by more than $\delta$, together with an optimal payment system $(r,p)$ for $W$ at quota $Q$.
We write $x_i$ for the distribution of voter $i$ in $(r,p)$, and $R_h$ and $P_c$ refer to the reserve totals and total payments in $(r,p)$, whereas $R_h(W)$ refers to the uniform payment system.
Since each payment of a voter is at most her reserve, every reserve satisfies $r_i\ge 1/(u_i(W)+1)$, so $R_h(W)\le R_h$ for every loser $h$.
By \cref{lem:opt}, we have
\begin{equation}\label{eq:basic}
r_i\ge\tfrac1K,\quad p_{ic}\ge\tfrac{1}{8K^2},\quad\text{and}\quad P_c<Q\ \Rightarrow\ p_{ic} = r_i\ \text{ for all } i\in N_c.
\end{equation}
Besides $\theta$, our proof uses the constants in \cref{tab:constants}; note that $\theta = \eta/(100nK)$, $\eta = \beta/(1000K^2)$, $\beta = \xi/(100K^2)$, and $\xi = \alpha/(1000K^2)$.
Each constant is much smaller than the preceding one, so that the errors arising at each scale are absorbed by the margin provided at the preceding scale.
A winner $c\in W$ is \emph{slack} if $P_c\le Q-\alpha$, and \emph{tight} otherwise; by~\eqref{eq:basic}, every voter pays her reserve to each slack winner that she approves.
A loser $h$ is \emph{critical} if $R_h\ge Q-\eta$.
For each voter $i$, let $D_i$ be the set of slack winners approved by $i$.

\begin{table}[t]
\centering
\small
\begin{tabular}{@{}lll@{}}
\toprule
Constant & Value & Role\\
\midrule
$\alpha$ & $1/(10K^2)$ & a winner $c$ is slack if $P_c\le Q-\alpha$\\
$\xi$ & $1/(10^4K^4)$ & amount of the transfers in \cref{lem:choice,lem:cross}\\
$\beta$ & $1/(10^6K^6)$ & loss of harmonic entropy allowed in \cref{lem:choice}\\
$\eta$ & $1/(10^9K^8)$ & a loser $h$ is critical if $R_h\ge Q-\eta$\\
$\theta$ & $1/(10^{11}nK^9)$ & local search makes progress at least $\theta$ or stops\\
\bottomrule
\end{tabular}
\caption{Constants used in the proof of \cref{thm:collapse}.}
\label{tab:constants}
\end{table}

Fix a loser $h$.
An \emph{$h$-allocation} is obtained from $(r,p)$ by letting each voter outside $N_h$ move parts of her reserve to those of her payments that are equal to her reserve; the voters in $N_h$ keep their distributions.
We write $\hat r_i$ and $\hat p_{ic}$ for the resulting reserves and payments and $\hat P_c$ for the resulting total payments.
Note that an $h$-allocation need not be a payment system, as a payment may exceed the remaining reserve.
Since the entries of all voters sum to $n = KQ$, every $h$-allocation satisfies
\begin{equation}\label{eq:totals}
\sum_{c\in W}(Q-\hat P_c) = R_h - Q + \rho,
\end{equation}
where $\rho$ denotes the total remaining reserve of the voters outside $N_h$.
A natural way to obtain an $h$-allocation is an \emph{$h$-spending process}.
At each moment, some voters outside $N_h$ are active; each active voter raises her payments to all of her approved winners whose total payment is currently below $Q$, each at unit rate, and lowers her reserve accordingly.
A voter can be active only if her reserve is positive and she approves a winner whose total payment is below $Q$, and the process is \emph{complete} if, at its end, no voter can be active.
For example, if all voters who can be active are active at the same time, the rates change only when a reserve reaches zero or a total payment reaches $Q$, which happens at most $n+k$ times, so the process ends and is complete.
Since every raised payment belongs to a winner $c$ with $P_c<Q$, it starts at the reserve by~\eqref{eq:basic}, so the process indeed yields an $h$-allocation, and no total payment exceeds $Q$.
The following lemma, which adapts arguments of \citet[Theorems~6.2 and~6.3]{BeckerGrPe26}, shows how an $h$-allocation yields a swap.

\begin{lemma}\label{lem:swap}
Let $h\notin W$ with $R_h\le Q+\theta$, let $w\in W$ with $P_w<Q$, and let $(\hat r,\hat p)$ be an $h$-allocation such that $\hat P_c\le Q$ for every $c\in W\setminus\{w\}$, and every voter $i\in N_w\setminus N_h$ satisfies $\hat r_i = 0$ and $\hat p_{iw}\ge\hat p_{ic}$ for all $c\in A_i\cap W$.
Then $\HE_Q(W\setminus\{w\}\cup\{h\})\ge\HE_Q(W) + R_h - \hat P_w$.
\end{lemma}

\begin{proof}
We construct a payment system for $W' = W\setminus\{w\}\cup\{h\}$, which we call the \emph{post-swap payment system}.
\begin{itemize}
\item A voter $i\in N_h\cap N_w$ keeps her distribution and pays $p_{iw}$, which equals $r_i$ by~\eqref{eq:basic}, to $h$ instead of $w$.
\item A voter $i\in N_h\setminus N_w$ replaces $x_i$ by $\Phi(x_i)$, where the appended entry is her payment to $h$; her reserve remains a largest entry, and none of her payments increases.
\item A voter $i\in N_w\setminus N_h$ uses $\hat p_i$, with $\hat p_{iw}$ as her reserve and $\hat p_{ic}$ as her payment to each other winner $c$; this is a valid distribution since $\hat r_i = 0$ and $\hat p_{iw}$ is a largest entry.
\item Every other voter keeps her distribution.
\end{itemize}
Every payment to a winner $c\in W\setminus\{w\}$ is at most the corresponding payment in $(\hat r,\hat p)$, so the total payment to $c$ is at most $\hat P_c\le Q$.
If $N_h\subseteq N_w$, the total payment to $h$ is $R_h\le P_w<Q$.
Otherwise, some voter $i\in N_h\setminus N_w$ pays $t_1(x_i)\le r_i - \frac{1}{K(K+1)}$ to $h$ by (H2), so the total payment to $h$ is at most $R_h - \frac{1}{K(K+1)}<Q$.

By (H6), each voter $i\in N_h\setminus N_w$ gains $t_0(x_i) = r_i$ in harmonic entropy.
Consider a voter $i\in N_w\setminus N_h$.
Every payment that she raised started at $r_i$, and since $\hat r_i = 0$, her raises sum to $r_i$; hence $\sum_c(\hat p_{ic} - r_i)^+ = r_i$, which by~\eqref{eq:levels} means that $t_1(\hat p_i) = r_i$.
Therefore, $\Phi(\hat p_i)$ lowers her raised payments back to $r_i$ and appends an entry $r_i$, so it coincides with $x_i$ up to the order of the entries, and by (H6), her harmonic entropy decreases by $t_0(\hat p_i) = \hat p_{iw}$.
The harmonic entropy of every other voter does not change.
Since $p_{iw} = r_i$ for every $i\in N_h\cap N_w$, the total change is $\sum_{i\in N_h\setminus N_w}r_i - \sum_{i\in N_w\setminus N_h}\hat p_{iw} = R_h - \hat P_w$.
\end{proof}

We first show that no reserve total exceeds $Q$ by more than $\delta$.

\begin{lemma}\label{lem:reserve}
Every loser $h$ satisfies $R_h\le Q+\delta$.
\end{lemma}

\begin{proof}
Suppose for contradiction that $R_h>Q+\delta$ for some loser $h$, and choose $v$ with $\delta<v<\theta$ and $Q+v<R_h$.
In this proof, we allow voters with weights: the reserve and payments of a voter, as well as the harmonic entropy of her distribution, are multiplied by her weight when they enter the totals and the objective.
We split each voter in $N_h$ into two voters with the same ballot and distribution, a \emph{frozen} voter of weight $(Q+v)/R_h$ and a \emph{free} voter of the remaining weight; this changes neither the totals nor the objective, and the frozen voters have reserve total $Q+v$.
Consider a complete spending process in which the frozen voters keep their distributions and all other voters, including the free voters, may spend their reserves.
By the analogue of~\eqref{eq:totals}, the total payments fall short of $kQ$ by $v$ plus the remaining reserve, so some $w\in W$ ends with a total payment below $Q$.
We construct the post-swap payment system for $W\setminus\{w\}\cup\{h\}$ as in the proof of \cref{lem:swap}, with the frozen voters in place of $N_h$ and with the free voters paying nothing to $h$.
Some voter $i\in N_h$ does not approve $w$, since otherwise $R_h\le P_w<Q$.
The frozen voter obtained from $i$ has weight at least $Q/n = 1/K$, so the total payment to $h$ is at most $Q+v - \frac{1}{K^2(K+1)}<Q$.
The rest of the proof of \cref{lem:swap} applies verbatim and shows that the harmonic entropy of this payment system is greater than $\HE_Q(W) + v$.
Finally, we merge each frozen voter with the corresponding free voter by giving the original voter the weighted average of their two distributions.
This is a valid distribution, it leaves all totals unchanged, and by the concavity of $F$ (H1), it does not decrease the objective.
Hence some swap increases $\HE_Q(W)$ by more than $v>\delta$, a contradiction.
\end{proof}

The next lemma collects the consequences of \cref{lem:reserve} for critical losers.

\begin{lemma}\label{lem:spend}
Let $h$ be a critical loser.
Every complete $h$-spending process leaves a total remaining reserve of at most $2K\eta$ to the voters outside $N_h$.
Moreover, every voter outside $N_h$ approves a slack winner.
\end{lemma}

\begin{proof}
Consider a complete $h$-spending process, and let $c\in W$ with $\hat P_c<Q$.
Then $c$ stays below $Q$ throughout the process, so every voter in $N_c\setminus N_h$ raises her payment to $c$ whenever she is active and, as the process is complete, ends with zero reserve.
In particular, she pays $c$ at least as much as any other winner, since all of her raised payments started at $r_i$ and her other payments are at most $r_i$.
As $R_h\le Q+\delta<Q+\theta$ by \cref{lem:reserve}, \cref{lem:swap} applies to $c$, and since no swap increases $\HE_Q(W)$ by more than $\delta<\theta$, we obtain $\hat P_c>R_h-\theta\ge Q-\eta-\theta$.
This also holds if $\hat P_c = Q$.
By~\eqref{eq:totals}, the remaining reserve is $\sum_{c\in W}(Q-\hat P_c) + Q - R_h\le k(\eta+\theta)+\eta\le 2K\eta$.
Finally, a voter outside $N_h$ who approves no slack winner can raise each of her at most $k$ payments by less than $\alpha$, so she keeps a reserve of more than $\frac1K - k\alpha>2K\eta$, a contradiction.
\end{proof}

In \cref{lem:reserve,lem:spend}, the winner leaving the committee is one whose total payment ends below $Q$, which is determined by the spending process.
We now show that, by steering the process, this winner can be chosen among all slack winners approved by a given voter.

\begin{lemma}\label{lem:choice}
Let $h$ be a critical loser, let $i$ be a voter outside $N_h$, and let $w\in D_i$.
Then there is an $h$-allocation $(\hat r,\hat p)$ that satisfies the assumptions of \cref{lem:swap} with $\hat P_w<Q+\beta$, in which $\hat p_{ic}>r_i+5\alpha$ for every $c\in D_i$ and $\hat p_{ic}\le r_i+\alpha$ for every tight winner $c$ approved by $i$.
\end{lemma}

\begin{proof}
For every ordered pair $(e,e')$ of distinct winners in $D_i$ such that some voter approves $e$ but neither $e'$ nor $h$, we select one such voter; the same voter may be selected for several pairs, and there are at most $k^2$ selected voters, none of whom is $i$.
Consider the following complete $h$-spending process.
First, the selected voters are active simultaneously for time $\xi$; during this time, each slack winner receives at most $k^2\xi<\alpha$, so it stays below $Q$, and since each selected voter spends at most $k\xi<\frac1K$, she raises her payment to each slack winner that she approves by exactly $\xi$.
Next, the voters outside $N_h\cup\{i\}$ are active in an arbitrary order until none of them can be active.
Finally, voter $i$ is active until she cannot be active anymore.
Since the activity of $i$ only raises total payments, no other voter can be active afterwards, so the process is indeed complete.
Let $b$ be a winner whose payment from $i$ was raised the most during the activity of $i$.
If $i$ has reserve left, we add it to her payment to $b$, even if this raises the total payment to $b$ above $Q$.
For each $c\in A_i\cap W$, let $z_c$ denote the total raise of $i$'s payment to $c$, including this addition.
The result is an $h$-allocation, since $i$ only raises payments that were raised during the process and therefore started at $r_i$.

As $i$ spends her entire reserve $r_i\ge\frac1K$ on at most $k$ winners, we have $z_b\ge\frac{1}{Kk}$.
By \cref{lem:spend}, her remaining reserve before the addition is at most $2K\eta$, so her payment to $b$ was raised by at least $\frac{1}{Kk}-2K\eta>\alpha$ during her activity.
Hence $b$ is slack, and it stayed below $Q$ while the other voters were active.
Consequently, every voter in $N_b\setminus(N_h\cup\{i\})$ ends with zero reserve and pays $b$ at least as much as any other winner, and $\hat P_b\le Q+2K\eta$.
Thus \cref{lem:swap} applies to $b$, and the post-swap payment system for $W\setminus\{b\}\cup\{h\}$ has harmonic entropy at least $\HE_Q(W) + R_h - \hat P_b\ge\HE_Q(W) - \eta - 2K\eta$.

We claim that $z_e>z_b-\beta$ for every $e\in D_i$.
Suppose that $z_e\le z_b-\beta$ for some $e\in D_i$, so that $e\ne b$.
If the total payment to $e$ had stayed below $Q$ until the end of the activity of $i$, then $i$ would have raised her payment to $e$ whenever she was active and would have spent her entire reserve while being active, so $z_e$ would be her largest raise, a contradiction.
Hence $\hat P_e = Q$.
If every voter approving $e$ also approves $b$, then each of them pays $b$ at least as much as $e$ in $(\hat r,\hat p)$: a voter $a\in N_h$ pays her reserve $r_a$ to $b$ since $b$ is slack, every other voter except $i$ raised her payment to $b$ whenever she raised her payment to $e$, as $b$ stayed below $Q$, and $i$ pays $b$ at least $\beta$ more than $e$.
Then $\hat P_b\ge\hat P_e+\beta = Q+\beta>Q+2K\eta$, a contradiction.
Otherwise, some voter $a$ approves $e$ but not $b$.
We claim that the total payment to $e$ in the post-swap payment system for $W\setminus\{b\}\cup\{h\}$ is at most $Q-\xi$.
Indeed, if $a\in N_h$, then $a$ replaces her payment $r_a$ to $e$ by at most $t_1(x_a)\le r_a-\frac{1}{K(K+1)}$, and if $a\notin N_h$, then the voter selected for $(e,b)$ raised her payment to $e$ by $\xi$ during the process, but uses her original distribution in the post-swap payment system.
Therefore, $i$ can raise her payment to $e$ by $\beta/3<\xi$ in the post-swap payment system, taking this amount from her largest entries by lowering them together.
Since her payment to $e$ is $r_i+z_e\le r_i+z_b-\beta$, whereas her largest entry is her reserve $r_i+z_b$, her reserve remains a largest entry, her largest entry decreases by at least $\beta/(3K)$, and by (H4), no water level increases.
The resulting payment system for $W\setminus\{b\}\cup\{h\}$ has harmonic entropy at least $\HE_Q(W) - \eta - 2K\eta + \beta/(3K)>\HE_Q(W)+\theta$, contradicting the choice of $W$.
This proves the claim.

By the claim, $z_w>z_b-\beta>\alpha$, so $w$ was below $Q$ when $i$ became active, and hence while the other voters were active.
If $w\ne b$, we exchange the raises of $i$ to $b$ and $w$.
After the exchange, $b$ receives a raise of $z_w$ from $i$, which is at most the raise of $b$ during the activity of $i$, so the total payment to $b$ is at most $Q$; the total payment to $w$ is at most $Q - z_w + z_b<Q+\beta$.
Every voter in $N_w\setminus(N_h\cup\{i\})$ ends with zero reserve and pays $w$ at least as much as any other winner, and after the exchange, so does $i$.
Hence the assumptions of \cref{lem:swap} hold for $w$, with $\hat P_w<Q+\beta$.
Finally, by the claim, every $c\in D_i$ receives a raise of more than $z_b-\beta\ge\frac{1}{Kk}-\beta>5\alpha$ from $i$, so $\hat p_{ic}>r_i+5\alpha$, whereas the payment of $i$ to a tight winner is raised by less than $\alpha$ and was at most $r_i$ before.
\end{proof}

By \cref{lem:swap,lem:choice}, the post-swap payment system for $W\setminus\{w\}\cup\{h\}$ obtained from the $h$-allocation in \cref{lem:choice} has harmonic entropy greater than $\HE_Q(W) - \eta - \beta\ge\HE_Q(W) - 2\beta$.

\subsection{Opposite Approvals}\label{subsec:cross}

Our next lemma compares the water levels of a distribution after two opposite transfers.
Intuitively, raising a small entry at the expense of the largest entries lowers the water levels, and the lemma states that the decrease at each level is at least the increase that the opposite transfer causes at the next level.
Let $x$ be the distribution of a voter in $(r,p)$, and let $s$ be an entry of $x$ with $x_s<t_0(x)-3\xi$.
Let $B$ be the set of entries $a$ with $x_a\ge t_0(x)-\xi$, and let $b = |B|$.
For $-\xi\le z\le\xi$ and nonnegative weights $(\omega_a)_{a\in B}$ summing to one, let $x^{(z)}$ be obtained from $x$ by adding $z$ to $x_s$ and subtracting $\omega_az$ from $x_a$ for each $a\in B$.

\begin{lemma}\label{lem:consecutive}
For every $\ell\ge 1$, the level $t_\ell(x^{(z)})$ does not depend on the weights $\omega$ and is nonincreasing in $z$, and it does not depend on $z$ if $\ell\ge 16K^2$.
Moreover, $t_1(x^{(-\xi)}) - t_1(x)\le\frac{\xi}{b+1}$, and for every $\ell\ge 1$,
\[
t_\ell(x) - t_\ell(x^{(\xi)})\ \ge\ t_{\ell+1}(x^{(-\xi)}) - t_{\ell+1}(x).
\]
\end{lemma}

\begin{proof}
Let $\ell\ge 1$ and $|z|\le\xi$.
By (H2), $t_\ell(x^{(z)})\le t_0(x^{(z)}) - \frac{1}{K(K+1)}\le t_0(x)+\xi-\frac{1}{K(K+1)}<t_0(x)-2\xi$, so all entries of $B$ exceed $t_\ell(x^{(z)})$.
By (H5), $t_\ell(x^{(z)})$ does not depend on $\omega$, and by (H3), the maximum in~\eqref{eq:levels} can be restricted to sets $S\supseteq B$.
For such a set, $\sum_{a\in S}x^{(z)}_a$ equals $\sum_{a\in S}x_a$ if $s\in S$ and $\sum_{a\in S}x_a - z$ otherwise.
Hence $t_\ell(x^{(z)})$ is a maximum of affine functions of $z$ with slope $0$ (if $s\in S$) or $-\frac{1}{|S|+\ell}\ge-\frac{1}{b+1}$ (if $s\notin S$), so it is nonincreasing and convex in $z$, and $t_1(x^{(-\xi)})-t_1(x)\le\frac{\xi}{b+1}$.
If $\ell\ge 16K^2$, all entries of $x^{(z)}$ are at least $\frac{1}{8K^2}-\xi>\frac{1}{\ell+1}\ge t_\ell(x^{(z)})$ by~\eqref{eq:basic} and (H2), so by (H3), the set of all entries attains the maximum, and $t_\ell(x^{(z)})$ does not depend on $z$.
In particular, both sides of the claimed inequality are zero for $\ell\ge 16K^2$.

Now let $\ell<16K^2$, and call a set $S$ \emph{active} at index $\ell$ if it attains $t_\ell(x^{(z)})$ for some $|z|\le\xi$.
By (H2), $t_\ell(x^{(z)}) - t_{\ell+1}(x^{(z)})\ge\frac{1}{(17K^2)^2}>3\xi$.
We claim that every set $S$ active at index $\ell$ is contained in every set $S'$ active at index $\ell+1$.
Indeed, let $S$ attain $t_\ell(x^{(z_1)})$ and $S'$ attain $t_{\ell+1}(x^{(z_2)})$.
By (H3), every entry of $S$ is at least $t_\ell(x^{(z_1)})$ at $z_1$, so at $z_2$, it is at least $t_\ell(x^{(z_1)})-2\xi\ge t_\ell(x^{(z_2)})-3\xi>t_{\ell+1}(x^{(z_2)})$, where we used that all slopes are in $[-\frac12,0]$; by (H3), the entry belongs to $S'$.
It follows that the slope of every set active at index $\ell$ is at most the slope of every set active at index $\ell+1$: if $s\in S$, then $s\in S'$ and both slopes are $0$, and otherwise the slope of $S$ is $-\frac{1}{|S|+\ell}$, which is less than both $0$ and $-\frac{1}{|S'|+\ell+1}$ since $|S|\le|S'|$.
Since $t_\ell(x^{(z)})$ and $t_{\ell+1}(x^{(z)})$ are convex and piecewise affine with slopes given by active sets, the average slope of the former on $[0,\xi]$ is at most the average slope of the latter on $[-\xi,0]$, which is the claimed inequality.
\end{proof}

We are now ready to show that two approvers of a tight winner cannot have opposite approvals of a critical loser and a slack winner.

\begin{lemma}\label{lem:cross}
Let $s$ be a tight winner, $w$ a slack winner, and $h$ a critical loser.
Then there are no two approvers $i,j$ of $s$ such that $i$ approves $w$ but not $h$, and $j$ approves $h$ but not $w$.
\end{lemma}

\begin{proof}
Suppose for contradiction that such voters $i$ and $j$ exist, and let $W' = W\setminus\{w\}\cup\{h\}$; note that $s\in W'$, since $s$ is tight and $w$ is slack.
Apply \cref{lem:choice} to $h$, $i$, and $w$, and consider the post-swap payment system for $W'$, whose harmonic entropy is greater than $\HE_Q(W)-2\beta$.
Let $y_i$ and $y_j$ be the distributions of $i$ and $j$ in it.
By the proof of \cref{lem:swap}, $\Phi(y_i)$ coincides with $x_i$ up to the order of the entries, $t_1(y_i) = r_i$, and $y_j = \Phi(x_j)$, where the appended entry is the payment of $j$ to $h$.
Moreover, every winner $c\in W\setminus\{w\}$ receives at most $Q$ minus the amount by which $\Phi$ lowers the payment of $j$ to $c$, and $h$ receives at most $R_h - (r_j - t_1(x_j))\le Q+\theta-\frac{1}{K(K+1)}$.

We compare two changes.
The \emph{forward change} modifies the post-swap payment system: $i$ raises her payment to $s$ by $\xi$, and $j$ lowers her payment to $s$ by $\xi$.
The \emph{reverse change} modifies $(r,p)$: $i$ lowers her payment to $s$ by $\xi$, and $j$ raises her payment to $s$ by $\xi$.
Both changes keep the total payment to $s$ unchanged; we specify them below and check that they respect all other limits.
Since $(r,p)$ is optimal, the reverse change does not increase harmonic entropy, so the gain of the forward change is at least the sum of the gains of both changes.
We show that this sum is at least $\xi/K^2$; then the forward change yields a payment system for $W'$ with harmonic entropy greater than $\HE_Q(W)-2\beta+\xi/K^2>\HE_Q(W)+\theta$, contradicting the choice of $W$.

\emph{Voter $i$.}
Let $f = |D_i|\ge 1$.
In the forward change, $i$ takes $\xi/f$ from each of the $f$ entries of $y_i$ that correspond to her reserve and to the winners in $D_i\setminus\{w\}$.
By \cref{lem:choice}, these entries exceed $r_i+5\alpha$, whereas all other entries of $y_i$, including her payment to $s$, are at most $r_i+\alpha$.
Since all of these $f$ entries decrease by the same amount $\xi/f<4\alpha$, they still exceed all other entries, so her largest entry decreases by exactly $\xi/f$, and by (H4), no level increases.
In the reverse change, $i$ lowers $x_{is}\ge\frac{1}{8K^2}>\xi$ by $\xi$ and adds $\xi/(f+1)$ to her reserve and to each of her payments to the $f$ winners in $D_i$; these entries equal $r_i$, and each slack winner can receive $\xi/(f+1)<\alpha$ without exceeding $Q$.
We claim that the gains of $i$ in the two changes sum to at least $\frac{\xi}{f}-\frac{\xi}{f+1}\ge\frac{\xi}{K^2}$.

If $x_{is}\ge r_i-3\xi$, then in the reverse change, all changed entries exceed $t_1(x_i)\le r_i-\frac{1}{K(K+1)}<r_i-4\xi$ before and after the change, so by (H5), only the largest entry changes, and the gain is $-\frac{\xi}{f+1}$, while the forward gain is at least $\frac{\xi}{f}$.

Otherwise, $x_{is}<r_i-3\xi$, so $P_s = Q$ by~\eqref{eq:basic}, and no voter raised her payment to $s$ in the $h$-allocation; hence $y_{is} = x_{is}$.
Let $y_i'$ be the distribution of $i$ after the forward change, and let $\tau = t_1(y_i')$.
Since $t_1(y_i) = r_i$, every entry changes by at most $\xi$, and no level increases, (H2) gives $r_i-\xi\le\tau\le r_i$.
We compare $\Phi(y_i')$ with $\Phi(y_i)$, which coincides with $x_i$.
The entry for $s$ is $x_{is}+\xi<\tau$, so $\Phi$ does not change it; the entries of $y_i'$ that are at least $r_i$ are lowered to $\tau$ instead of $r_i$; the entries of $y_i'$ in $[\tau,r_i)$ are lowered to $\tau$; the appended entry is $\tau$ instead of $r_i$; and all other entries are unchanged.
Hence $\Phi(y_i')$ arises from $x_i$ by adding $\xi$ to $x_{is}$ and lowering some entries of $x_i$ that are at least $\tau\ge r_i-\xi$ to $\tau$, by a total of $\xi$.
In the notation of \cref{lem:consecutive} with $x = x_i$, this means that $\Phi(y_i') = x^{(\xi)}$ for suitable weights, and its largest entry is $\tau\le r_i-\xi/b$, since at most $b$ entries, each at most $r_i$, are lowered to $\tau$ by a total of $\xi$.
By (H6), $F(y_i) = F(x_i) - t_0(y_i)$ and $F(y_i') = F(x^{(\xi)}) - t_0(y_i')$, so the forward gain is
\[
\frac{\xi}{f} + F(x^{(\xi)}) - F(x_i)\ \ge\ \frac{\xi}{f}+\frac{\xi}{b}+\sum_{\ell\ge 1}\bigl(t_\ell(x_i) - t_\ell(x^{(\xi)})\bigr).
\]
The reverse change produces $x^{(-\xi)}$ for suitable weights and raises the largest entry by $\frac{\xi}{f+1}$, so its gain is $-\frac{\xi}{f+1} - \sum_{\ell\ge1}\bigl(t_\ell(x^{(-\xi)}) - t_\ell(x_i)\bigr)$.
All of these sums are finite by \cref{lem:consecutive}, and by its last inequality, the two gains sum to at least
\[
\frac{\xi}{f}-\frac{\xi}{f+1}+\frac{\xi}{b} - \bigl(t_1(x^{(-\xi)}) - t_1(x_i)\bigr)\ \ge\ \frac{\xi}{f}-\frac{\xi}{f+1}+\frac{\xi}{b}-\frac{\xi}{b+1}\ \ge\ \frac{\xi}{f}-\frac{\xi}{f+1}.
\]

\emph{Voter $j$.}
Let $t = t_1(x_j)$, so that the payment of $j$ to $s$ in $y_j$ is $\min\{x_{js},t\}$.
If $x_{js}\ge t+\xi$, then $\Phi$ lowers the payment of $j$ to $s$ by at least $\xi$, so the total payment to $s$ in the post-swap payment system is at most $Q-\xi$.
In this case, $i$ alone can make her forward change, which increases harmonic entropy by at least $\xi/f\ge\xi/K>2\beta+\theta$, a contradiction.
Hence we may assume that $x_{js}<t+\xi<r_j-3\xi$, and we apply \cref{lem:consecutive} to $x = x_j$, with $B$ and $b$ referring to $x_j$.
In the reverse change, $j$ raises $x_{js}$ by $\xi$ and lowers her largest entries together by a total of $\xi$; this produces $x^{(\xi)}$ for suitable weights and lowers her largest entry by at least $\xi/b$, so her gain is at least $\frac{\xi}{b}+\sum_{\ell\ge1}\bigl(t_\ell(x_j) - t_\ell(x^{(\xi)})\bigr)$.
In the forward change, $j$ lowers her payment to $s$, which is $\min\{x_{js},t\}\ge\frac{1}{8K^2}>\xi$, by $\xi$ and adds $\frac{\xi}{b+1}$ to each of the $b$ entries of $y_j$ corresponding to $B$ and to the appended entry.
All of these $b+1$ entries equal $t$ in $y_j$, since $\Phi$ lowers every entry of $B$, which is at least $r_j-\xi>t$, to $t$.
This is feasible: $\Phi$ lowered the payment of $j$ to each winner corresponding to an entry of $B$ by at least $r_j-\xi-t\ge\frac{1}{K(K+1)}-\xi>\xi$, and $h$ receives at most $Q+\theta-\frac{1}{K(K+1)}<Q-\xi$ before the change.
Moreover, the reserve of $j$ remains a largest entry, and her largest entry increases by exactly $\frac{\xi}{b+1}$.

If $x_{js}\ge t-2\xi$, then all changed entries exceed $t_1(y_j) = t_2(x_j)\le t-\frac{1}{(K+1)(K+2)}<t-3\xi$ before and after the forward change, so by (H5), the forward gain is exactly $-\frac{\xi}{b+1}$, and the gains of $j$ sum to at least $\frac{\xi}{b}-\frac{\xi}{b+1}>0$, since $t_\ell(x^{(\xi)})\le t_\ell(x_j)$ by \cref{lem:consecutive}.

Otherwise, $x_{js}<t-2\xi$, so $y_{js} = x_{js}$.
Let $y_j'$ be the distribution of $j$ after the forward change.
We claim that $t_\ell(y_j') = t_{\ell+1}(x^{(-\xi)})$ for every $\ell\ge1$.
Let $T$ be the set of entries $a$ of $x_j$ with $x_{ja}\ge t$; it contains $B$ but not $s$.
In $y_j'$, the entries corresponding to $T$ and the appended entry are at least $t$, and their sum is $(|T|+1)t+\xi$, since $\Phi$ lowers the entries in $T$ to $t$ and the forward change adds $\xi$ to these entries in total.
In $x^{(-\xi)}$, the entries in $T$ are at least $t$, and their sum is $\sum_{a\in T}x_{ja}+\xi = (|T|+1)t+\xi$ as well, because $\sum_{a\in T}(x_{ja}-t) = t$ by (H3).
All other entries of $y_j'$ and $x^{(-\xi)}$ coincide.
Hence for every $t'<t$, the condition $\sum_a(y'_{ja}-t')^+\le\ell t'$ is equivalent to $\sum_a(x^{(-\xi)}_a-t')^+\le(\ell+1)t'$, since the two sums differ by exactly $t'$.
As $t_\ell(y_j')\le t_1(y_j)+\xi = t_2(x_j)+\xi<t$ and $t_{\ell+1}(x^{(-\xi)})\le t_2(x_j)+\xi<t$ by (H2) and (H6), the second formula in~\eqref{eq:levels} proves the claim.
Since also $t_\ell(y_j) = t_{\ell+1}(x_j)$ by (H6), the forward gain is $-\frac{\xi}{b+1}-\sum_{\ell\ge1}\bigl(t_{\ell+1}(x^{(-\xi)})-t_{\ell+1}(x_j)\bigr)$, and by \cref{lem:consecutive}, the gains of $j$ sum to at least $\frac{\xi}{b}-\frac{\xi}{b+1}>0$.

Altogether, the gains in the two changes sum to at least $\xi/K^2$, which completes the proof.
\end{proof}

\subsection{Proof of \texorpdfstring{\cref{thm:collapse}}{Theorem 9.2}}\label{subsec:collapse-proof}

Recall that $R_h$ and $P_c$ refer to the optimal payment system $(r,p)$, whereas $R_h(W)$ refers to the uniform payment system.
Part~(a) follows from \cref{lem:reserve}, since $R_h(W)\le R_h$ for every loser $h$.

For part~(b), call a voter \emph{external} if she approves no critical loser.
We first show that every tight winner $s$ without external approvers satisfies $N_s\subseteq N_h$ for some critical loser $h$.
Since $P_s>Q-\alpha>0$, the set $N_s$ is nonempty.
Let $i\in N_s$ approve the fewest critical losers among the voters in $N_s$; as $i$ is not external, she approves at least one.
If $i$ approves every critical loser, then so does every voter in $N_s$, and every critical loser $h$ satisfies $N_s\subseteq N_h$.
Otherwise, $i$ does not approve some critical loser, so by \cref{lem:spend}, she approves a slack winner $w$.
Since $P_s>Q-\alpha\ge P_w$ and $p_{as}\le r_a = p_{aw}$ for every $a\in N_s\cap N_w$, some voter in $N_s$ does not approve $w$.
Let $j\in N_s\setminus N_w$.
By \cref{lem:cross}, every critical loser approved by $j$ is approved by every voter in $N_s\cap N_w$, in particular by $i$.
By the choice of $i$, it follows that $i$ and $j$ approve exactly the same critical losers.
Therefore, every voter in $N_s\cap N_w$ approves all critical losers approved by $i$, and so does every voter in $N_s\setminus N_w$.
Hence every critical loser $h$ approved by $i$ satisfies $N_s\subseteq N_h$.

Let $t = \max\{Q-\theta,\ \max_{h\notin W}R_h(W)\}$.
We now modify $(r,p)$.
First, every voter $i$ who is not external replaces her distribution by a convex combination of it and her distribution in the uniform payment system, in which her reserve and all of her payments equal $1/(u_i(W)+1)$, such that her reserve decreases by $\min\{2\theta,\ r_i - 1/(u_i(W)+1)\}$.
Consider a critical loser $h$.
By \cref{lem:reserve}, $R_h - t\le Q+\delta-(Q-\theta)<2\theta$, and $R_h - t\le R_h - R_h(W) = \sum_{i\in N_h}(r_i - 1/(u_i(W)+1))$.
Since the voters in $N_h$ are not external, either one of them lowers her reserve by $2\theta$, or all of them lower their reserves to $1/(u_i(W)+1)$; in both cases, the reserve total of $h$ becomes at most $t$.
Next, consider a tight winner $s$ without external approvers, and let $h$ be a critical loser with $N_s\subseteq N_h$.
Since every payment is at most the reserve of the same voter, the total payment to $s$ is now at most the reserve total of $h$, and hence at most $t$.
Every slack winner receives payments equal to the reserves of its approvers, which are largest entries and therefore do not increase, so its total payment remains at most $Q-\alpha<t$.

It remains to consider the tight winners with external approvers and the noncritical losers.
When a voter lowers her reserve by some amount in the first step, each of her payments moves toward $1/(u_i(W)+1)$ in the same proportion as her reserve, so since each payment is at most her reserve, it decreases by at most this amount; moreover, the sum of her at most $k$ payments increases by this amount, so her payments increase by at most $K$ times this amount in total.
Thus the payments increase by at most $2nK\theta$ in total, and since every total payment was at most $Q\le t+\theta$, the total payments exceed $t$ by at most $k\theta+2nK\theta<\eta/2$ in total.
Each winner $c$ whose total payment exceeds $t$ is tight and has an external approver, who lowers her payment to $c$ by the excess and adds this amount to her reserve; this is possible since her payment is at least $\frac{1}{8K^2}>\eta/2$, and her reserve remains a largest entry.
These changes do not affect critical losers, which external voters do not approve, and since the reserves increase by less than $\eta/2$ in total, they raise the reserve total of each noncritical loser by less than $\eta/2$.
Since no reserve increased before, every noncritical loser ends with a reserve total less than $Q-\eta+\eta/2<t$.
We obtain a payment system in which every total payment and every reserve total is at most $t$.
\qed

\section{Selection and Prediction with Short Ballots}\label{sec:short-hard}

By \cref{thm:short}, a committee in the Droop core+ can be found efficiently when ballots are short.
In this section, we show that this positive result does not extend to the selection and prediction problems of \cref{sec:select}: these problems remain hard even when every voter approves at most two candidates.
As in \cref{sec:short}, we write $Q = n/(k+1)$ for the Droop quota.
We use the following consequence of \cref{lem:bpi}: if every candidate is approved by at most $2Q$ voters, then a committee satisfies BPI if and only if it is in the Droop core+.
Indeed, every approver $i$ of a member $c$ of a committee $W$ has $u_i(W)\ge 1$, so $R_c(W)\le |N_c|/2\le Q$.

\subsection{Selecting Committees}\label{subsec:select2}

Our reductions for selection are based on the following construction.
In the resulting elections, the committees in the Droop core+ other than one fixed committee correspond to the solutions of a system of linear inequalities in which one item is chosen from each of several groups.

\begin{lemma}\label{lem:groups}
Let $I_1,\dots,I_g$ be disjoint nonempty sets of items, and for $j = 1,\dots,h$, let $t_j$ be a positive integer and $a_{ji}$ a nonnegative integer for each item $i$, where $g+h\ge 4$.
Call a set $S$ of items \emph{feasible} if it contains exactly one item of each set $I_\ell$ and satisfies $\sum_{i\in S}a_{ji}\ge t_j$ for every $j$.
One can construct, in time polynomial in the number of items and the sum of all numbers $t_j$ and $a_{ji}$, an election with committee size $k = 2g+h$ in which the items are candidates and every voter approves at most two candidates, together with a set $T$ of $k$ candidates and a set $C_0$ of $k-g$ candidates, such that the following statements hold.
\begin{enumerate}
\item[(i)] A committee satisfies BPI if and only if it is in the Droop core+, which holds if and only if it is $T$ or $C_0\cup S$ for a feasible set $S$.
\item[(ii)] The only locally optimal committee is $T$.
\end{enumerate}
\end{lemma}

\begin{proof}
For each $\ell$, we add two inequalities with threshold $1$ and coefficient $1$ on the items of $I_\ell$ and $0$ on all other items.
This yields $k$ inequalities, which we number $1,\dots,k$, keeping the notation $t_j$ and $a_{ji}$ for their thresholds and coefficients.
For each inequality $j$, we introduce a \emph{test} candidate $\tau_j$, and we let $T = \{\tau_1,\dots,\tau_k\}$; we also introduce a set $C_0$ of $k-g$ further candidates.
Let $\mu = 1+\max_j\sum_i a_{ji}$ and $Q = \sum_{j=1}^k(\mu(k-g)+t_j)$.
For each $j$, the candidate $\tau_j$ is approved by $2\mu$ voters who also approve $c$, for each $c\in C_0$, by $2a_{ji}$ voters who also approve $i$, for each item $i$, and by $Q-\mu(k-g)+t_j-2\sum_i a_{ji}$ voters who approve no other candidate, which is a positive number since $Q\ge k\mu(k-g)\ge 2\mu(k-g)$ and $\sum_i a_{ji}<\mu$; there are no other voters.

Every voter approves exactly one test candidate, and $\tau_j$ has $Q+\mu(k-g)+t_j\le 2Q$ approvers, so $n = kQ+Q$, and $Q$ is indeed the Droop quota.
Every other candidate has at most $2\mu k$ approvers, and $2\mu k\le Q/2$ since $k-g = g+h\ge 4$.
Hence, by the observation at the beginning of this section, a committee satisfies BPI if and only if it is in the Droop core+, and BPI can only be violated by a test candidate.
Consider a committee $W$ and a test candidate $\tau_j\notin W$.
Every approver of $\tau_j$ approves at most one other candidate, so $R_{\tau_j}(W)$ is the number of approvers of $\tau_j$ minus half the number of those whose other approved candidate belongs to $W$, i.e.,
\[
R_{\tau_j}(W) = Q + t_j + \mu|C_0\setminus W| - \sum_{i\in W}a_{ji},
\]
where the sum is over the items in $W$.
Since $\sum_i a_{ji}<\mu$, we have $R_{\tau_j}(W)\le Q$ if and only if $C_0\subseteq W$ and $\sum_{i\in W}a_{ji}\ge t_j$.

We now show that if every test candidate outside $W$ satisfies this condition, then $W$ is $T$ or $C_0\cup S$ for a feasible set $S$.
Suppose that $W\ne T$.
Then some test candidate is outside $W$, so $C_0\subseteq W$, and only $g$ members of $W$ lie outside $C_0$.
For each $\ell$, consider the set consisting of the two test candidates for $I_\ell$ and the items of $I_\ell$.
It contains a member of $W$, since a test candidate for $I_\ell$ outside $W$ requires an item of $I_\ell$ in $W$, and it contains at least two members of $W$ unless both of these test candidates are outside $W$.
Since these sets are disjoint for different $\ell$, each of them contains exactly one member of $W$, which is an item of $I_\ell$, and no other test candidate belongs to $W$.
Hence $W = C_0\cup S$, where $S$ contains exactly one item of each $I_\ell$, and since all test candidates lie outside $W$, the set $S$ satisfies all inequalities.
Conversely, $T$ and the committees $C_0\cup S$ for feasible sets $S$ satisfy the condition for every test candidate outside them.
This proves~(i).

For~(ii), let $W\ne T$ be a committee, $\tau_j\notin W$, and $c\in W\setminus T$.
Removing $c$ from $W$ decreases the PAV score by at most the number of approvers of $c$, which is at most $Q/2$, and adding $\tau_j$ afterwards increases it by at least half the number of approvers of $\tau_j$, which is more than $Q/2$.
Hence $W$ is not locally optimal.
On the other hand, each member of $T$ has more than $Q$ approvers, none of whom approves another member of $T$, so removing it from $T$ decreases the PAV score by more than $Q$, whereas adding any other candidate increases it by at most $Q/2$.
Thus $T$ is locally optimal.
\end{proof}

We are now ready to show that selecting a committee remains hard for short ballots.

\begin{theorem}\label{thm:select2}
Let $\mathcal{P}$ be the property of being in the Droop core+ or that of satisfying BPI.
Statements (a)--(d) of \cref{thm:select} hold even when every voter approves at most two candidates.
Moreover, in this case, deciding whether some committee with property $\mathcal{P}$ contains a given candidate is W[1]-hard with respect to $k$, and deciding whether every such committee contains it is co-W[1]-hard with respect to $k$.
\end{theorem}

\begin{proof}
Membership in the respective classes holds by \cref{thm:select}.
For (a)--(d), consider a CNF formula with $v$ variables; repeating a clause if necessary, we may assume that $v$ plus the number of clauses is at least four.
We apply \cref{lem:groups} with a set $I_\ell$ of two items for each variable, corresponding to its two literals, and with one inequality for each clause, which has threshold $1$ and coefficient $1$ on the literals of the clause.
A set of items is then feasible if and only if it consists of the literals that are true under a satisfying assignment.
Hence, by \cref{lem:groups}(i), for $c\in C_0$ and $\tau\in T$, the committees with property $\mathcal{P}$ that contain $c$ correspond one-to-one to the satisfying assignments, every committee with property $\mathcal{P}$ contains $\tau$ if and only if the formula is unsatisfiable, and the number of committees with property $\mathcal{P}$ is one more than the number of satisfying assignments.
Since deciding the satisfiability of CNF formulas is NP-complete and counting their satisfying assignments is \#P-complete under parsimonious reductions~\citep{AroraBa09,Valiant79}, this proves (a)--(d).

For the parameterized hardness, we reduce from multicolored clique: given a graph $G = (V,E)$ whose vertex set is partitioned into $r\ge 2$ classes $V_1,\dots,V_r$, decide whether $G$ contains a clique with one vertex in each class.
This problem is W[1]-hard with respect to $r$ (see, e.g., \citep{CyganFoKo15}).
We number the vertices $1,\dots,|V|$; for distinct $p$ and $q$, let $E_{pq} = E_{qp}$ be the set of edges between $V_p$ and $V_q$, and for $e\in E_{pq}$, let $e_p$ denote the endpoint of $e$ in $V_p$.
We may assume that all of these sets are nonempty.
We apply \cref{lem:groups} with the $g = r+r(r-1)/2$ sets $V_p$ and $E_{pq}$ for $p<q$, whose elements serve as items, and with the inequalities
\[
\sum_{u\in S\cap V_p}u + \sum_{e\in S\cap E_{pq}}(|V|-e_p)\ \ge\ |V| \quad\text{and}\quad \sum_{u\in S\cap V_p}(|V|-u) + \sum_{e\in S\cap E_{pq}}e_p\ \ge\ |V|
\]
for all distinct $p$ and $q$.
If $S$ contains exactly one vertex $u$ of $V_p$ and one edge $e$ of $E_{pq}$, these two inequalities state that $u\ge e_p$ and $u\le e_p$, respectively.
Hence the feasible sets are exactly the sets consisting of the vertices of a clique with one vertex in each class and the edges between these vertices.
Since $k = 2g+2r(r-1)$ depends only on $r$, choosing $c\in C_0$ and $\tau\in T$ as above yields the desired parameterized reductions.
\end{proof}

\Cref{thm:select2} stands in contrast to \cref{thm:short}, by which a committee in the Droop core+ can be found in polynomial time when every voter approves at most two candidates.
In fact, by \cref{lem:groups}(ii), every run of local search PAV in the elections of the proof ends at the committee $T$, which is in the Droop core+.
The difficulty therefore does not come from local search, but from the other committees in the Droop core+, which correspond to the satisfying assignments of a formula.
Likewise, the W[1]-hardness stands in contrast to the fixed-parameter tractability of finding some committee in the Droop core+ with respect to $k$ (\cref{sec:short}).
The bound of two approvals cannot be lowered: if every voter approves at most one candidate, a committee is in the Droop core+ if and only if it contains every candidate with more than $Q$ approvers, as one can see from \cref{lem:bpi} by letting every voter keep her entire unit as her reserve, and there are at most $k$ such candidates, so the selection problems for the Droop core+ and BPI become easy.

Since a committee in the ordinary Droop core can be computed in polynomial time~\citep{BeckerGrPe26}, our hardness result for finding a committee in the Droop core+ relies on fractional participation.
The difficulty of selection, however, persists even for the ordinary Droop core.

\begin{proposition}\label{prop:ordinary}
Even when every voter approves at most two candidates, deciding whether a given candidate belongs to some committee in the ordinary Droop core is NP-hard, and deciding whether it belongs to every such committee is coNP-hard.
\end{proposition}

\begin{proof}
A committee $W$ is in the ordinary Droop core if there is no set $N'$ of voters and set $Y$ of candidates with $|N'|>Q|Y|$ such that every voter in $N'$ approves more candidates in $Y$ than in $W$.
We modify the construction in the proof of \cref{lem:groups}, applied to a CNF formula as in the proof of \cref{thm:select2}: we now let $Q = 2\sum_{j=1}^k(\mu(k-g)+t_j)-k$, and we choose the number of voters who approve only $\tau_j$ so that $\tau_j$ has $Q+2\mu(k-g)+2t_j-1$ approvers, which is possible since $Q>2\mu$.
Again $n = (k+1)Q$, and every candidate outside $T$ has at most $2\mu k\le Q$ approvers.
For a committee $W$ and a test candidate $\tau_j\notin W$, the number of approvers of $\tau_j$ who approve no member of $W$ is
\[
Q+2t_j-1+2\mu|C_0\setminus W|-2\sum_{i\in W}a_{ji}.
\]
Since all of these numbers are integers, this is at most $Q$ if and only if $\sum_{i\in W}a_{ji}\ge t_j+\mu|C_0\setminus W|$, i.e., if and only if $C_0\subseteq W$ and $\sum_{i\in W}a_{ji}\ge t_j$, which is the condition in the proof of \cref{lem:groups}.

If $W$ is in the ordinary Droop core, then for every test candidate $\tau_j\notin W$, the approvers of $\tau_j$ who approve no member of $W$ cannot deviate to $\{\tau_j\}$, so the condition holds, and $W$ is $T$ or $C_0\cup S$ for a feasible set $S$ by the proof of \cref{lem:groups}.
Conversely, let $W$ be $T$ or $C_0\cup S$ for a feasible set $S$, and consider $N'$ and $Y$ as above.
Each voter in $N'$ approves exactly one test candidate $\tau_j$.
If she approves no member of $W$ and $\tau_j\in Y$, we charge her to $\tau_j$; otherwise, her other approved candidate belongs to $Y$, and we charge her to it.
A candidate outside $T$ is charged at most $2\mu k\le Q$ times.
A test candidate $\tau_j$ is charged only if $\tau_j\notin W$, in which case $W = C_0\cup S$ and $\tau_j$ is charged at most $Q+2t_j-1-2\sum_{i\in S}a_{ji}<Q$ times.
Hence $|N'|\le Q|Y|$, and $W$ is in the ordinary Droop core.
The hardness now follows as in the proof of \cref{thm:select2}.
\end{proof}

\subsection{Predicting Local Search}\label{subsec:predict2}

We now turn to prediction.
When every voter approves at most two candidates, the PAV score of a committee only depends on how many voters approve each of its members and each pair of its members.
The next lemma, which is the counterpart of \cref{lem:realize} for short ballots, shows that every quadratic function with polynomially bounded integer coefficients arises in this way.
For a polynomial $f$ in $k$ variables, we call $x\in\{0,1\}^k$ a \emph{local maximum} of $f$ if changing a single entry of $x$ does not increase $f$.

\begin{lemma}\label{lem:quad}
Let $k\ge 2$, and let $f$ be a polynomial of degree at most two in $k$ variables with integer coefficients.
One can construct, in time polynomial in $k$ and the sum of the absolute values of the coefficients of $f$, an election with committee size $k$ in which every voter approves at most two candidates and the candidates are partitioned into $k$ slots, each consisting of a positive and a negative candidate, such that the following statements hold, where for $x\in\{0,1\}^k$, we write $W_x$ for the committee that contains, for each $j$, the positive candidate of the $j$-th slot if $x_j = 1$ and its negative candidate otherwise.
\begin{enumerate}
\item[(i)] The difference $\PAV(W_x) - f(x)$ is the same for all $x\in\{0,1\}^k$.
\item[(ii)] Every swap that increases the PAV score of a committee $W_x$ leads to a committee $W_{x'}$, where $x'$ differs from $x$ in a single entry.
\item[(iii)] A committee is locally optimal if and only if it is $W_x$ for a local maximum $x$ of $f$.
\end{enumerate}
\end{lemma}

\begin{proof}
Write $f(x) = a_0+\sum_j a_jx_j+\sum_{j<j'}a_{jj'}x_jx_{j'}$.
A voter who approves two candidates $c$ and $c'$ contributes $[c\in W]+[c'\in W]-\frac12[c\in W]\,[c'\in W]$ to $\PAV(W)$, where $[\cdot]$ denotes the indicator function.
For all $j<j'$ with $a_{jj'}<0$, we add $2|a_{jj'}|$ voters who approve the positive candidates of the $j$-th and the $j'$-th slot; at $W_x$, they contribute $2|a_{jj'}|(x_j+x_{j'})+a_{jj'}x_jx_{j'}$.
For all $j<j'$ with $a_{jj'}>0$, we add $2a_{jj'}$ voters who approve the negative candidate of the $j$-th slot and the positive candidate of the $j'$-th slot; at $W_x$, they contribute $2a_{jj'}(1-x_j+x_{j'})-a_{jj'}(1-x_j)x_{j'}$, which is $a_{jj'}x_jx_{j'}$ plus a linear function of $x$.
Next, for each $j$, we add voters who approve only the positive or only the negative candidate of the $j$-th slot, who contribute $x_j$ and $1-x_j$, respectively, so that the coefficient of $x_j$ in the total contribution becomes $a_j$.
The voters added so far contribute $f(x)$ plus a constant to $\PAV(W_x)$.
Finally, for each slot, we add $2n_0+1$ voters who approve both of its candidates, where $n_0$ is the number of voters added before.
They contribute the same amount to every committee $W_x$, so (i) holds.

For~(ii), consider a swap from $W_x$ that removes a candidate of the $j$-th slot and adds a candidate of the $j'$-th slot for some $j'\ne j$.
The voters who approve both candidates of the $j$-th slot lose $2n_0+1$ in total, those who approve both candidates of the $j'$-th slot gain $(2n_0+1)/2$ in total, and each of the remaining $n_0$ voters gains at most one, so the swap decreases the PAV score.
Every other swap from $W_x$ exchanges the two candidates of a slot and thus leads to a committee $W_{x'}$ for a vector $x'$ that differs from $x$ in a single entry.

For~(iii), a committee that is not of the form $W_x$ contains both candidates of some slot and, since it has $k$ members, no candidate of another slot.
Replacing one of the former candidates by a candidate of the latter slot increases the PAV score by at least $(2n_0+1)-(2n_0+1)/2-n_0>0$.
Together with (i) and (ii), this shows~(iii).
\end{proof}

In contrast to \cref{lem:realize}, the coefficients in \cref{lem:quad} are polynomially bounded, so local search is fast in these elections; nevertheless, its outcome is hard to predict.

\begin{theorem}\label{thm:predict2}
Even when every voter approves at most two candidates, deciding whether some run of local search PAV from a given committee ends at a committee containing a given candidate is NP-complete, and deciding whether every such run does is coNP-complete.
The same holds if only swaps that increase the PAV score by the largest possible amount are allowed.
Moreover, statements (a)--(d) of \cref{thm:select} hold for local optimality even when every voter approves at most two candidates.
\end{theorem}

\begin{proof}
By \cref{sec:short}, every run consists of at most $3n$ swaps, so it can be guessed and checked in polynomial time; membership for (a)--(d) holds by \cref{thm:select}.
For hardness, consider a CNF formula with $v$ variables and $M$ clauses, each of which consists of at most three distinct literals.
For each variable $i$, we use two bits $p_i$ and $\bar p_i$, which correspond to its positive and its negative literal, respectively.
We also use a bit $y_j$ for each clause $j$ and an output bit $o$, so that there are $k = 2v+M+1$ bits.
For a clause $j$, let $\ell_j$ be the number of its literals whose bits equal $1$.
With $L = 10M+30$, let
\[
f = L\sum_{i=1}^v(p_i+\bar p_i-2p_i\bar p_i) + 5\sum_{j=1}^M y_j(2\ell_j-1) + 2o\Bigl(2\sum_{j=1}^M y_j-2M+1\Bigr),
\]
and apply \cref{lem:quad} to $f$, with the bits as its variables.

We first determine the local maxima of $f$.
Changing $p_i$ or $\bar p_i$ changes the first sum by $L$ if $p_i = \bar p_i$ before the change and by $-L$ otherwise, and it changes the second sum by at most $10M<L$ in absolute value, since every $\ell_j$ changes by at most one.
Hence, at a local maximum, exactly one of $p_i$ and $\bar p_i$ equals~$1$; we call variable $i$ true if $p_i = 1$.
Changing $y_j$ from $0$ to $1$ increases $f$ by $5(2\ell_j-1)+4o$, which is at least $5$ if $\ell_j\ge 1$ and at most $-1$ otherwise; hence, at a local maximum, $y_j = 1$ if and only if clause $j$ is satisfied.
Similarly, changing $o$ from $0$ to $1$ increases $f$ by $2(2\sum_jy_j-2M+1)$, which is positive if and only if $y_j = 1$ for all $j$.
Therefore, the local maxima of $f$ correspond one-to-one to the truth assignments, and $o = 1$ exactly for the satisfying ones.

Let $W_0$ be the committee $W_x$ for the all-zero vector $x$, and let $c$ be the positive candidate of the slot of $o$.
By \cref{lem:quad}, every run of local search PAV from $W_0$ consists of committees of the form $W_x$, and it ends at $W_x$ for a local maximum $x$ of $f$, so its final committee contains $c$ if and only if the corresponding assignment is satisfying.
Conversely, every truth assignment is reached by a run in which every swap increases the PAV score by the largest possible amount.
Indeed, starting from the all-zero vector, as long as $p_i = \bar p_i = 0$ for some $i$, setting $p_i$ or $\bar p_i$ to $1$ increases $f$ by exactly $L$, since all $y_j$ are still $0$, whereas every other change increases $f$ by at most $5\cdot 5<L$; so we may set $p_i$ or $\bar p_i$ to $1$ according to the assignment, one variable after another.
Afterwards, no change of $p_i$ or $\bar p_i$ increases $f$, so every continuation ends at the local maximum that corresponds to the assignment.
Since swaps between committees of the form $W_x$ increase the PAV score by the same amount as the corresponding changes increase $f$, some run from $W_0$, with or without the restriction to the largest increases, ends at a committee containing $c$ if and only if the formula is satisfiable, and every run ends at a committee containing the negative candidate of the slot of $o$ if and only if the formula is unsatisfiable.

By \cref{lem:quad}(iii), the locally optimal committees also correspond one-to-one to the truth assignments, and they contain $c$ exactly for the satisfying ones; since the problems used in the proof of \cref{thm:select2} remain NP-complete and \#P-complete under parsimonious reductions when every clause has at most three literals~\citep{AroraBa09,Valiant79}, this proves (a)--(c) of \cref{thm:select} for local optimality.
For (d), we add a bit $o'$ and the term $o'(o-1)$ to $f$.
Changing $o'$ does not change $f$ if $o = 1$, and setting $o'$ to $1$ decreases $f$ if $o = 0$.
Moreover, changing $o$ from $0$ to $1$ now increases $f$ by $2(2\sum_jy_j-2M+1)+o'$, which is still positive if and only if $y_j = 1$ for all $j$.
Hence the local maxima are those above with $o' = 0$, together with those with $o = o' = 1$, so their number is $2^v$ plus the number of satisfying assignments, which proves~(d).
\end{proof}

When every voter approves at most two candidates, every run of local search PAV consists of polynomially many swaps, so its outcome can be computed in polynomial time if the improving swap in each step is chosen by a deterministic rule (\cref{sec:short}).
\Cref{thm:predict2} shows that the difficulty of predicting local search then comes from the choice among improving swaps: in our elections, the first swaps of a run choose a truth assignment, and this choice remains open even among the swaps with the largest gain.
This stands in contrast to the elections in the proof of \cref{thm:select2}, where every run ends at the same committee.

\section{Conclusion}\label{sec:conclusion}

In this paper, we have studied the computational complexity of the Droop core+ and of local search PAV.
On the negative side, we have shown that finding a committee in the Droop core+ is PLS-complete, and that local search PAV, as well as local search with respect to harmonic entropy, may need a number of swaps exponential in the committee size to reach even a committee that satisfies BPI, regardless of how the improving swaps are chosen and even from the outcomes of standard rules.
Moreover, deciding whether a given candidate belongs to some committee in the Droop core+ is NP-complete, even when every voter approves at most two candidates, and predicting the outcome of local search PAV is PSPACE-complete.
For ballots of size two, deciding whether some run of local search PAV from a given committee elects a given candidate remains NP-complete, even if only swaps with the largest gain are allowed, whereas with a deterministic rule for choosing the swaps, the outcome can be computed in polynomial time.
On the positive side, we have shown that once local search with respect to harmonic entropy at the Droop quota can no longer make noticeable progress, the Droop core+ coincides with BPI; as a consequence, a committee in the Droop core+ can be computed in time that is exponential only in the smaller of the committee size and the maximum ballot length.
Overall, our results indicate that the difficulty of finding a committee in the Droop core+ comes from the arithmetic of PAV scores, whose differences can be exponentially small: both our hardness results and our algorithm for finding such a committee apply equally to BPI, which only concerns deviations toward a single candidate.
Interestingly, the ordinary Droop core can be computed in polynomial time~\citep{BeckerGrPe26}, so our hardness result for finding a committee in the Droop core+ relies on fractional participation, which allows a deviation to exceed the Droop quota by only an exponentially small amount, as in our elections.
In contrast, the difficulty of selecting a committee persists when every voter approves at most two candidates and even for the ordinary Droop core.

\subsection*{Declaration of generative AI use}
The authors used GPT-6 Astra as a research assistant when exploring proof ideas and revising the exposition. They take full responsibility for the content and conclusions of the work.

\bibliographystyle{plainnat}
\bibliography{bib}

@book{AroraBa09,
  author    = {Sanjeev Arora and Boaz Barak},
  title     = {Computational Complexity: A Modern Approach},
  publisher = {Cambridge University Press},
  year      = {2009}
}

@article{AzizBrCo17,
  author  = {Haris Aziz and Markus Brill and Vincent Conitzer and Edith Elkind and Rupert Freeman and Toby Walsh},
  title   = {Justified representation in approval-based committee voting},
  journal = {Social Choice and Welfare},
  volume  = {48},
  number  = {2},
  pages   = {461--485},
  year    = {2017}
}

@inproceedings{AzizElHu18,
  author    = {Haris Aziz and Edith Elkind and Shenwei Huang and Martin Lackner and Luis S{\'a}nchez-Fern{\'a}ndez and Piotr Skowron},
  title     = {On the complexity of extended and proportional justified representation},
  booktitle = {Proceedings of the 32nd AAAI Conference on Artificial Intelligence (AAAI)},
  pages     = {902--909},
  year      = {2018}
}

@inproceedings{AzizGaGu15,
  author    = {Haris Aziz and Serge Gaspers and Joachim Gudmundsson and Simon Mackenzie and Nicholas Mattei and Toby Walsh},
  title     = {Computational aspects of multi-winner approval voting},
  booktitle = {Proceedings of the 14th International Conference on Autonomous Agents and Multiagent Systems (AAMAS)},
  pages     = {107--115},
  year      = {2015}
}

@misc{BeckerGrPe26,
  author = {Patrick Becker and Matthias Greger and Dominik Peters},
  title  = {Existence of the core in approval-based committee elections},
  note   = {arXiv:2609.11912v2},
  year   = {2026}
}

@inproceedings{BredereckFaIg18,
  author    = {Robert Bredereck and Piotr Faliszewski and Ayumi Igarashi and Martin Lackner and Piotr Skowron},
  title     = {Multiwinner elections with diversity constraints},
  booktitle = {Proceedings of the 32nd AAAI Conference on Artificial Intelligence (AAAI)},
  pages     = {933--940},
  year      = {2018}
}

@article{BrillGoPe24,
  author  = {Markus Brill and Paul G{\"o}lz and Dominik Peters and Ulrike Schmidt-Kraepelin and Kai Wilker},
  title   = {Approval-based apportionment},
  journal = {Mathematical Programming},
  volume  = {203},
  number  = {1--2},
  pages   = {77--105},
  year    = {2024}
}

@misc{Casey26,
  author = {Matthew M. Casey},
  title  = {Two paths to core+},
  note   = {arXiv:2612.06283},
  year   = {2026}
}

@inproceedings{CaseyEl26,
  author    = {Matthew M. Casey and Edith Elkind},
  title     = {Justified representation: {F}rom {H}are to {D}roop},
  booktitle = {Proceedings of the 21st Conference on Web and Internet Economics (WINE)},
  pages     = {556--573},
  year      = {2026}
}

@inproceedings{ElsasserTs11,
  author    = {Robert Els{\"a}sser and Tobias Tscheuschner},
  title     = {Settling the complexity of local max-cut (almost) completely},
  booktitle = {Proceedings of the 38th International Colloquium on Automata, Languages and Programming (ICALP)},
  pages     = {171--182},
  year      = {2011}
}

@book{GareyJo79,
  author    = {Michael R. Garey and David S. Johnson},
  title     = {Computers and Intractability: A Guide to the Theory of {NP}-Completeness},
  publisher = {W. H. Freeman},
  year      = {1979}
}

@misc{GolzYa26,
  author = {Paul G{\"o}lz and Hannane Yaghoubizade},
  title  = {Approval-based apportionment: {L}ike portioning, approximately like committee voting},
  note   = {arXiv:2608.27605},
  year   = {2026}
}

@article{JohnsonPaYa88,
  author  = {David S. Johnson and Christos H. Papadimitriou and Mihalis Yannakakis},
  title   = {How easy is local search?},
  journal = {Journal of Computer and System Sciences},
  volume  = {37},
  number  = {1},
  pages   = {79--100},
  year    = {1988}
}

@inproceedings{KraiczyEl24,
  author    = {Sonja Kraiczy and Edith Elkind},
  title     = {A lower bound for local search proportional approval voting},
  booktitle = {Proceedings of the 32nd Annual European Symposium on Algorithms (ESA)},
  pages     = {82:1--82:14},
  year      = {2024}
}

@book{LacknerSk23,
  author    = {Martin Lackner and Piotr Skowron},
  title     = {Multi-Winner Voting with Approval Preferences},
  publisher = {Springer},
  year      = {2023}
}

@misc{MichelSc24,
  author = {Lukas Michel and Alex Scott},
  title  = {Superpolynomial smoothed complexity of 3-{FLIP} in local max-cut},
  note   = {arXiv:2310.19594},
  year   = {2024}
}

@inproceedings{MonienTs10,
  author    = {Burkhard Monien and Tobias Tscheuschner},
  title     = {On the power of nodes of degree four in the local max-cut problem},
  booktitle = {Proceedings of the 7th International Conference on Algorithms and Complexity (CIAC)},
  pages     = {264--275},
  year      = {2010}
}

@article{Nair82,
  author  = {Mohan Nair},
  title   = {On {C}hebyshev-type inequalities for primes},
  journal = {The American Mathematical Monthly},
  volume  = {89},
  number  = {2},
  pages   = {126--129},
  year    = {1982}
}

@inproceedings{Peters25,
  author    = {Dominik Peters},
  title     = {The core of approval-based committee elections with few seats},
  booktitle = {Proceedings of the 34th International Joint Conference on Artificial Intelligence (IJCAI)},
  pages     = {4014--4022},
  year      = {2025}
}

@article{Savitch70,
  author  = {Walter J. Savitch},
  title   = {Relationships between nondeterministic and deterministic tape complexities},
  journal = {Journal of Computer and System Sciences},
  volume  = {4},
  number  = {2},
  pages   = {177--192},
  year    = {1970}
}

@article{SchafferYa91,
  author  = {Alejandro A. Sch{\"a}ffer and Mihalis Yannakakis},
  title   = {Simple local search problems that are hard to solve},
  journal = {SIAM Journal on Computing},
  volume  = {20},
  number  = {1},
  pages   = {56--87},
  year    = {1991}
}

@article{SkowronFaLa16,
  author  = {Piotr Skowron and Piotr Faliszewski and J{\'e}r{\^o}me Lang},
  title   = {Finding a collective set of items: {F}rom proportional multirepresentation to group recommendation},
  journal = {Artificial Intelligence},
  volume  = {241},
  pages   = {191--216},
  year    = {2016}
}

@inproceedings{Thiele1895,
  author    = {Thorvald N. Thiele},
  title     = {Om flerfoldsvalg},
  booktitle = {Oversigt over det Kongelige Danske Videnskabernes Selskabs Forhandlinger},
  pages     = {415--441},
  year      = {1895}
}

@phdthesis{Tscheuschner12,
  author = {Tobias Tscheuschner},
  title  = {The Complexity of Local Max-Cut},
  school = {University of Paderborn},
  year   = {2012}
}

@article{Valiant79,
  author  = {Leslie G. Valiant},
  title   = {The complexity of computing the permanent},
  journal = {Theoretical Computer Science},
  volume  = {8},
  number  = {2},
  pages   = {189--201},
  year    = {1979}
}

@inproceedings{PapadimitriouScYa90,
  author    = {Christos H. Papadimitriou and Alejandro A. Sch{\"a}ffer and Mihalis Yannakakis},
  title     = {On the complexity of local search},
  booktitle = {Proceedings of the 22nd Annual ACM Symposium on Theory of Computing (STOC)},
  pages     = {438--445},
  year      = {1990}
}

@inproceedings{FabrikantPaTa04,
  author    = {Alex Fabrikant and Christos Papadimitriou and Kunal Talwar},
  title     = {The complexity of pure {N}ash equilibria},
  booktitle = {Proceedings of the 36th Annual ACM Symposium on Theory of Computing (STOC)},
  pages     = {604--612},
  year      = {2004}
}

@inproceedings{JiangMuWa20,
  author    = {Zhihao Jiang and Kamesh Munagala and Kangning Wang},
  title     = {Approximately stable committee selection},
  booktitle = {Proceedings of the 52nd Annual ACM Symposium on Theory of Computing (STOC)},
  pages     = {463--472},
  year      = {2020}
}

@inproceedings{SanchezFernandezElLa17,
  author    = {Luis S{\'a}nchez-Fern{\'a}ndez and Edith Elkind and Martin Lackner and Norberto Fern{\'a}ndez and Jes{\'u}s A. Fisteus and Pablo {Basanta Val} and Piotr Skowron},
  title     = {Proportional justified representation},
  booktitle = {Proceedings of the 31st AAAI Conference on Artificial Intelligence (AAAI)},
  pages     = {670--676},
  year      = {2017}
}

@article{NemhauserWoFi78,
  author  = {George L. Nemhauser and Laurence A. Wolsey and Marshall L. Fisher},
  title   = {An analysis of approximations for maximizing submodular set functions---{I}},
  journal = {Mathematical Programming},
  volume  = {14},
  number  = {1},
  pages   = {265--294},
  year    = {1978}
}

@article{Neumann28,
  author  = {John {von Neumann}},
  title   = {Zur {T}heorie der {G}esellschaftsspiele},
  journal = {Mathematische Annalen},
  volume  = {100},
  number  = {1},
  pages   = {295--320},
  year    = {1928}
}

@article{Droop1881,
  author  = {Henry R. Droop},
  title   = {On methods of electing representatives},
  journal = {Journal of the Statistical Society of London},
  volume  = {44},
  number  = {2},
  pages   = {141--202},
  year    = {1881}
}

@inproceedings{PetersSk20,
  author    = {Dominik Peters and Piotr Skowron},
  title     = {Proportionality and the limits of welfarism},
  booktitle = {Proceedings of the 21st ACM Conference on Economics and Computation (EC)},
  pages     = {793--794},
  year      = {2020}
}

@inproceedings{MunagalaShWa22,
  author    = {Kamesh Munagala and Yiheng Shen and Kangning Wang},
  title     = {Auditing for core stability in participatory budgeting},
  booktitle = {Proceedings of the 18th Conference on Web and Internet Economics (WINE)},
  pages     = {292--310},
  year      = {2022}
}

@misc{Ai26,
  author = {Yizhou Ai},
  title  = {Full justified representation under {H}are and {D}roop quotas in polynomial time},
  note   = {arXiv:2608.05417},
  year   = {2026}
}

@misc{Teh26,
  author = {Nicholas Teh},
  title  = {Strengthening full justified representation: {E}fficient verification and computation},
  note   = {arXiv:2608.11500},
  year   = {2026}
}

@article{GoldbergPaSa13,
  author  = {Paul W. Goldberg and Christos H. Papadimitriou and Rahul Savani},
  title   = {The complexity of the homotopy method, equilibrium selection, and {L}emke--{H}owson solutions},
  journal = {ACM Transactions on Economics and Computation},
  volume  = {1},
  number  = {2},
  pages   = {9:1--9:25},
  year    = {2013}
}

@inproceedings{FearnleySa15,
  author    = {John Fearnley and Rahul Savani},
  title     = {The complexity of the simplex method},
  booktitle = {Proceedings of the 47th Annual ACM Symposium on Theory of Computing (STOC)},
  pages     = {201--208},
  year      = {2015}
}

@article{GilboaZe89,
  author  = {Itzhak Gilboa and Eitan Zemel},
  title   = {Nash and correlated equilibria: {S}ome complexity considerations},
  journal = {Games and Economic Behavior},
  volume  = {1},
  number  = {1},
  pages   = {80--93},
  year    = {1989}
}

@article{ConitzerSa08,
  author  = {Vincent Conitzer and Tuomas Sandholm},
  title   = {New complexity results about {N}ash equilibria},
  journal = {Games and Economic Behavior},
  volume  = {63},
  number  = {2},
  pages   = {621--641},
  year    = {2008}
}

@article{KaznatcheevCoJe20,
  author  = {Artem Kaznatcheev and David A. Cohen and Peter Jeavons},
  title   = {Representing fitness landscapes by valued constraints to understand the complexity of local search},
  journal = {Journal of Artificial Intelligence Research},
  volume  = {69},
  pages   = {1077--1102},
  year    = {2020}
}

@article{LeeSvVo10,
  author  = {Jon Lee and Maxim Sviridenko and Jan Vondr{\'a}k},
  title   = {Submodular maximization over multiple matroids via generalized exchange properties},
  journal = {Mathematics of Operations Research},
  volume  = {35},
  number  = {4},
  pages   = {795--806},
  year    = {2010}
}

@book{Schrijver86,
  author    = {Alexander Schrijver},
  title     = {Theory of Linear and Integer Programming},
  publisher = {Wiley},
  year      = {1986}
}

@book{ODonnell14,
  author    = {Ryan O'Donnell},
  title     = {Analysis of {B}oolean Functions},
  publisher = {Cambridge University Press},
  year      = {2014}
}

@book{CyganFoKo15,
  author    = {Marek Cygan and Fedor V. Fomin and {\L}ukasz Kowalik and Daniel Lokshtanov and D{\'a}niel Marx and Marcin Pilipczuk and Micha{\l} Pilipczuk and Saket Saurabh},
  title     = {Parameterized Algorithms},
  publisher = {Springer},
  year      = {2015}
}

@inproceedings{KaznatcheevVa25,
  author    = {Artem Kaznatcheev and Sofia Vazquez Alferez},
  title     = {Greed Is Slow on Sparse Graphs of Oriented Valued Constraints},
  booktitle = {Proceedings of the 31st International Conference on Principles and Practice of Constraint Programming (CP)},
  pages     = {18:1--18:13},
  year      = {2025}
}

@misc{HeimannHoHo26,
  author = {Sophia Heimann and Hung P. Hoang and Stefan Hougardy},
  title  = {Exponential Local Search in Bounded-Occurrence {MAX-CSP}},
  note   = {arXiv:2610.16898},
  year   = {2026}
}

\clearpage
\appendix

\section{Proof of \texorpdfstring{\cref{lem:favor}}{Lemma 5.4}}\label{app:starts}

Let $f$ be a local objective on $V$, let $\hat{x}\in\{-1,1\}^V$, consider the slots and the scores $g$ in the proof of \cref{prop:encode}, and let $n_1$ be the number of voters given by \cref{lem:realize}.
Before adding the voters of \cref{lem:pairs}, we add voters that favor the signs of $\hat{x}$.
For a binary slot $i$ of a variable $v$, call the candidate in $i$ with sign $\hat{x}_v$ the \emph{preferred} candidate of $i$.
As in \cref{sec:realize}, we temporarily give each single slot a second candidate and delete these extra candidates at the end.
Let $\mu = 8(n_1+1)$.
For each binary slot $i$ and each set $D$ of slots not containing $i$ with $|D|\in\{1,2\}$, consider the ballot that approves the preferred candidate of $i$ together with all candidates in $D$, and the ballot that approves the other candidate of $i$ together with all candidates in $D$.
We give these two ballots multiplicities $3\mu$ and $-3\mu$ if $|D| = 2$, and $-(k-1)\mu$ and $(k-1)\mu$ if $|D|=1$.
To make all multiplicities nonnegative, we add, for every slot $i$, each candidate $c$ of $i$, and each set $D$ of slots not containing $i$, $3\mu$ ballots approving $c$ and all candidates in $D$ if $|D|=2$, and $(k-1)\mu$ such ballots if $|D|=1$.
We call the former ballots \emph{signed} and the latter \emph{symmetric}.
Since $\mu$ is polynomial and there are $O(k^3)$ choices of $i$ and $D$, the number of new voters is polynomial.

For a set $X$ of candidates and a binary slot $i$, let $\tau_i(X)$ be $1$ if $X$ contains the preferred candidate of $i$ but not the other one, $-1$ if the reverse holds, and $0$ otherwise.
The two signed ballots for $i$ and $D$ have the same utility unless $\tau_i(X)\ne 0$, in which case their contributions to $\PAV(X)$ differ by $\tau_i(X)/(1 + \sum_{h\in D}a_h(X))$.
Since every slot other than $i$ lies in exactly $k-1$ two-element sets $D$, the signed ballots contribute
\begin{equation}\label{eq:signed}
\mu\sum_{i\text{ binary}}\tau_i(X)\sum_{\{h,h'\}}\phi\bigl(a_h(X),a_{h'}(X)\bigr)
\end{equation}
to $\PAV(X)$, where the inner sum is over all pairs of slots other than $i$ and $\phi(a,a') = 3/(1+a+a') - 1/(1+a) - 1/(1+a')$ as in \cref{subsec:starts}.
For $a,a'\in\{0,1,2\}$, the values of $\phi$ are $\phi(0,0) = 1$, $\phi(0,1) = \phi(1,1) = 0$, $\phi(0,2) = -\frac13$, $\phi(1,2) = -\frac{1}{12}$, and $\phi(2,2) = -\frac{1}{15}$.
In a proper committee or a full set, every occupied slot $i$ has at most one empty slot among the other slots, so the signed ballots contribute zero.
The symmetric ballots are mapped to themselves by every permutation of the slots and by exchanging the two candidates of any slot; hence their contribution to $\PAV(X)$ depends only on the numbers $a_h(X)$ up to permutation, and they give every candidate the same number of approvals.
Every new ballot approves all candidates of some slot.
Hence, the election built so far still satisfies the assumptions of \cref{lem:criterion} with the same scores $g$, so after the voters of \cref{lem:pairs} are added, \cref{lem:criterion} and the proof of \cref{prop:encode} still apply, and \cref{prop:encode} remains valid.
Let $n_0$ be the number of voters before the voters of \cref{lem:pairs} are added, so that $\gamma = 12n_0+1$.
In each comparison below, the utility of each voter of \cref{lem:realize} differs by at most one between the two options, so these voters change the difference between the two PAV scores by at most $n_1$.

\emph{AV.}
By~\eqref{eq:signed} with $X = \{c\}$, the signed ballots give $\mu\binom{k}{2}$ approvals to each preferred candidate, $-\mu\binom{k}{2}$ to each other candidate of a binary slot, and none to candidates of single slots, while all other voters except the $n_1$ voters of \cref{lem:realize} give every candidate the same number of approvals.
Since $\mu\binom{k}{2}>n_1$, AV selects all $2|V|$ preferred candidates and $k-2|V|$ of the $k+1-2|V|$ single-slot candidates, i.e., a consistent proper committee with assignment $\hat{x}$.

\emph{Sequential PAV.}
Suppose that the current set $X$ contains at most one candidate per slot and $|X| = \ell\le k-1$.
Compare adding a candidate in an empty slot $h$ with adding one in an occupied slot $h'$.
The voters of \cref{lem:pairs} for $\{h,h'\}$ are indifferent, and for each of the other $k-1$ slots $h''$, those for $\{h,h''\}$ gain $\gamma/(1+a_{h''}(X))$ while those for $\{h',h''\}$ gain $\gamma/(2+a_{h''}(X))$, a difference of at least $\gamma/6$.
As $(k-1)\gamma/6 > n_0$, sequential PAV adds a candidate in an empty slot, so $X$ keeps at most one candidate per slot.
Among candidates in empty slots, the voters of \cref{lem:pairs} and the symmetric ballots are indifferent, and by~\eqref{eq:signed}, adding $c$ changes the contribution of the signed ballots by $\mu\,\tau_i(\{c\})\binom{k-\ell}{2}$ plus an amount that does not depend on $c$, where $i$ is the slot of $c$ (and $\tau_i(\{c\}) = 0$ if $i$ is single).
For $\ell\le k-2$, this favors a preferred candidate over any other candidate by at least $\mu > n_1$.
Since there are at least two single slots, all $2|V|$ preferred candidates are added in the first $2|V|\le k-1$ steps, and the output is a consistent proper committee with assignment $\hat{x}$.

\emph{Reverse sequential PAV.}
Initially, every slot contains one or two candidates of the current set $X$.
We first show that as long as some slot contains two candidates, a candidate is removed from such a slot, so every slot keeps at least one candidate.
Compare removing a candidate from a slot $h$ with two candidates with removing one from a slot $h'$ with one.
The voters of \cref{lem:pairs} for $\{h,h'\}$ are indifferent, and for each other slot $h''$, those for $\{h,h''\}$ lose $\gamma/(2+a_{h''}(X))$ while those for $\{h',h''\}$ lose $\gamma/(1+a_{h''}(X))$, a difference of at least $\gamma/12$; since $(k-1)\gamma/12 > n_0$, the removal is from a slot with two candidates.
Suppose that at least two slots contain two candidates, and consider the two possible removals from such a slot $i$.
The voters of \cref{lem:pairs} and the symmetric ballots are indifferent, and so are the signed ballots, except for the term of $i$, which is $\mu\sum\phi(a_h,a_{h'})$ if the preferred candidate is kept and its negative otherwise.
Every term of this sum is $0$, $-\frac{1}{12}$, or $-\frac{1}{15}$, and a pair containing another slot with two candidates gives a negative term.
Hence keeping the preferred candidate is worse by at least $2\mu/15 > n_1$, and the preferred candidate is removed.
Consequently, when only one slot $i$, belonging to a variable $v$, still contains two candidates, all other binary slots contain only their non-preferred candidates.
The two possible removals yield the full set $T$ that is consistent with assignment $-\hat{x}$ and a full set $T'$ in which $v$ is in conflict.
By \cref{lem:mean,lem:criterion}, $\PAV(T) - \PAV(T') = \frac{\lambda}{k+1}\bigl(\sum_h g(T-h) - \sum_h g(T'-h)\bigr)$.
If $\Delta_v(-\hat{x})\le 0$, then by \cref{lem:resolve}, every committee $T'-h$ satisfies $L\le f(-\hat{x})$, and $k-1$ of them contain a conflict; since bonuses are at most $k$,
\begin{align*}
\sum_h g(T'-h) &\le 2k^3(k+1)f(-\hat{x}) - (k-1)k^2 + (k+1)k\\
&< 2k^3(k+1)f(-\hat{x}) + 1 \le \sum_h g(T-h),
\end{align*}
where the strict inequality holds because $k\ge 3$, so $T$ is chosen.
Every removal from $T$ yields a consistent proper committee with assignment $-\hat{x}$.
If $T'$ is chosen, which requires $\Delta_v(-\hat{x})>0$, the final removal yields the committee $T'-h$ with assignment $(-\hat{x})^v$, since it is the only one with $L = f((-\hat{x})^v) > f(-\hat{x})$ and $2k^3$ exceeds every bonus.

In all cases, AV and sequential PAV return consistent proper committees with assignment $\hat{x}$, and reverse sequential PAV returns a consistent proper committee with assignment $-\hat{x}$ or $(-\hat{x})^v$ for a variable $v$ with $\Delta_v(-\hat{x})>0$.
\qed

\end{document}